\documentclass[aps,prd,twocolumn,nofootinbib,longbibliography]{revtex4-2}
\usepackage{amsmath,amssymb,amsfonts}
\usepackage{graphicx}
\usepackage{bm}
\usepackage{hyperref}

\renewcommand{\Box}{\square}
\newcommand{\dd}{\mathrm{d}}
\newcommand{\Ei}{\mathrm{Ei}}
\newcommand{\erf}{\mathrm{erf}}
\providecommand{\FR}[1]{}\renewcommand{\FR}[1]{\mathfrak{F}_{#1}} 

\newcommand{\Ms}{M}
\newcommand{\GN}{G_{\scriptscriptstyle D}}
\newcommand{\boxlevel}{1}
\makeatletter
\newcommand{\keybox}[2]{\ifnum\boxlevel<#1\relax
  \expandafter\@firstoftwo\else\expandafter\@secondoftwo\fi
  {#2}{\boxed{\;#2\;}}}
\makeatother

\begin{document}

\title{Nonsingular gravitational shock waves and the identification of regular
theories of gravity: from four to $D$ dimensions and toward black holes}

\author{C.~O.~Lousto}
\affiliation{Center for Computational Relativity and Gravitation,
School of Physics and Astronomy, Rochester Institute of Technology,
74 Lomb Memorial Drive, Rochester, New York 14623, USA}

\date{\today}

\begin{abstract}
The Aichelburg--Sexl shock wave of an ultrarelativistic particle has a
$\ln\rho$ profile whose curvature diverges at the source. Terms quadratic in
the curvature are known to make the profile finite but to leave a
logarithmic, parallelly propagated curvature singularity, which the
backreaction of $N_f$ massless quantum scalar fields softens without
removing. Here we use the shock wave as a diagnostic to identify the
gravitational actions, and their field equations, for which the solution is
nonsingular. For the plane-fronted wave ansatz the field equations of any
theory built from the metric, the Riemann tensor and its covariant
derivatives reduce exactly to the linear equation
$a(\partial_\perp^2)\,\partial_\perp^2 f = -16\pi \GN\, p\,
\delta^{(D-2)}(x_\perp)$, where $a(\Box)$ is the form factor of the spin-two
part of the graviton propagator. The known shock waves of general
relativity, quadratic gravity, large-$N_f$ semiclassical gravity, and
ghost-free infinite derivative gravity ($a=e^{-\Box/\Ms^2}$, with $\Ms$ the
nonlocality scale) correspond to particular choices of $a$. Beyond these, we
obtain in closed form the profiles of local theories with $2N+2$ derivatives
in $D$ dimensions and show that their Riemann tensor is finite if and only
if $2N+2>D$. This is also the power-counting condition for
super-renormalizability, provided the spin-zero part of the propagator has
the same ultraviolet behavior as the spin-two part. Exponential form factors
regularize the wave in all dimensions: the incomplete-gamma profile found by
Frolov and Zelnikov in the linearized theory is an exact solution, with
maximal curvature $\sim \GN\,p\,\Ms^{D-2}\,\delta(u)$. Lovelock terms do not
contribute to the field equations on this ansatz, so Lovelock gravity has
the singular wave of general relativity. Test particles and minimally
coupled fields crossing the ghost-free wave experience a positive, monotonic
and bounded Shapiro time delay. On-shell gravitons experience instead the
delay of general relativity when the form factors multiply only the terms
quadratic in the Ricci tensor and Ricci scalar, which do not modify the
three-graviton vertex; the causality criterion of Camanho \emph{et al.} is
then satisfied but does not discriminate among these theories. We review the
analogous program for static and rotating black holes in four and higher
dimensions, give the derivative-order rule for static sources, and relate
the boosted-Kerr limit to extended-source shock waves and gyratons. The
black-hole problem is harder, notably because, without a form factor in the
Weyl-squared term, every Ricci-flat metric, including the singular
Schwarzschild and Kerr solutions, remains an exact solution.
\end{abstract}

\maketitle

\section{Introduction}
\label{sec:intro}

Misner, Thorne and Wheeler called gravitational collapse ``the greatest
crisis in physics of all time'' \cite{Misner:1973prb}: by predicting
curvature singularities, general relativity signals the breakdown of its own
classical description, which Wheeler attributed to the onset of quantum
gravitational phenomena. A simple setting in which this breakdown can be
examined exactly is the field of a massless, ultrarelativistic point
particle, the Aichelburg--Sexl (AS) metric \cite{Aichelburg:1970dh},
obtained by boosting the Schwarzschild geometry to the speed of light at
fixed energy $p=\gamma m$ ($m$ the mass, $\gamma$ the Lorentz factor). It is an impulsive plane-fronted wave with
parallel rays (a $pp$-wave),
\begin{equation}
\dd s^2 = -\dd u\,\dd v + f(x_\perp)\,\delta(u)\,\dd u^2 + \dd x_\perp^2 ,
\label{eq:ppwave}
\end{equation}
where $u=t-z$, $v=t+z$, $x_\perp$ are the $D-2$ transverse coordinates,
$\rho\equiv|x_\perp|$, and $H(u,x_\perp)=f(x_\perp)\delta(u)$ is the full
metric function; in four dimensions $f\propto\ln\rho$. Such shock waves
dominate trans-Planckian two-particle scattering, where the eikonal
$S$-matrix is determined by the profile
\cite{tHooft:1987vrq,Dray:1984ha,Cardoso:2012qm}, so the short-distance
behavior of $f$ and of its curvature probes gravity at the smallest scales.

In general relativity (GR) the AS geometry has vanishing curvature
invariants but Riemann components that diverge as $1/\rho^2$ at the
particle's location. In Ref.~\cite{Campanelli:1995ex} Campanelli and the
present author showed that the quadratic terms
$\alpha R^2+\beta R_{\mu\nu}R^{\mu\nu}$ induced by vacuum polarization give
the exact profile $f=-8Gp[\ln(\rho/\rho_0)+K_0(\rho/\sqrt{-\beta})]$
($\rho_0$ an arbitrary length, $K_0$ a modified Bessel function of the
second kind), finite
at $\rho=0$, with the curvature singularity softened from $1/\rho^2$ to a
logarithmic, parallelly propagated (p.p.) one. Section~III of that paper
contains several ingredients developed here: the $D$-dimensional profile of
the fourth-order theory in terms of the Bessel functions $K_{2-D/2}$; the
Green formula for extended axisymmetric sources (used in GR for boosted
cosmic strings and domain walls \cite{Lousto:1990wn} and later applied to a
beam of null matter in quadratic gravity \cite{deReyNeto:2003ex}); the
interpretation of the higher-derivative correction as an extended effective
source for GR's equations; the factorized form
$\prod_j(\partial_\perp^2-m_j^2)$ of the shock-wave equation for local
theories of any derivative order; and the observation that curvature
polynomials without derivatives do not contribute to it. With Mazzitelli
\cite{Lousto:1996ep}, the one-loop backreaction of $N_f$ massless scalar
fields (semiclassical gravity in the large-$N_f$ limit), whose nonlocal form
factor $\sim\Box\ln(-\Box/\mu^2)$ is fixed by
the renormalization group, was found to soften the divergence to a doubly
logarithmic one without eliminating it. That paper also proved the lemma on
which the present analysis rests: any rank-two tensor built from the
curvature of the $pp$-wave is a linear combination of $g_{\mu\nu}$ and
${\cal F}(\partial_\perp^2)R_{\mu\nu}$. In both cases a better ultraviolet
behavior of the graviton propagator gave a milder shock-wave singularity.

These results have since been extended (see \cite{Baykal:2015fix} for a
review of $pp$-waves in modified gravity). Oikonomou
\cite{Oikonomou:2017wtx} found, for wide classes of
$F(R,R_{\mu\nu}R^{\mu\nu},R_{\mu\nu\alpha\beta}R^{\mu\nu\alpha\beta})$ and
$R+F({\cal G})$ theories, that $F(R)$ gravities rescale the GR solution,
Gauss--Bonnet gravities reproduce it, and only the Ricci-squared sector
produces new profiles. Kilicarslan \cite{Kilicarslan:2019njc} constructed
the exact shock wave of ghost-free infinite derivative gravity (IDG;
also called nonlocal or ghost-free gravity)
\cite{Biswas:2005qr,Biswas:2011ar,Modesto:2011kw,Biswas:2013cha},
$f=-8Gp[\ln(\rho/\rho_0)-\tfrac12\Ei(-\rho^2\Ms^2/4)]$, the first with a
finite profile and a finite Riemann tensor. Exact spinning generalizations
(gyratons) in Stelle's quadratic gravity \cite{Stelle:1977ry} and in IDG
followed \cite{Kolar:2021uiu}. Frolov and Zelnikov
\cite{Frolov:2015usa,Frolov:2015bia} computed the linearized field of
ultrarelativistic particles in ghost-free gravities in arbitrary dimension
and found a mass gap in head-on collisions (a threshold energy below
which no apparent horizon forms), and
Giacchini and de Paula Netto \cite{Giacchini:2018wlf} showed that local
theories with six or more derivatives already regularize the Newtonian
curvature invariants of $\delta$-like sources. Shock waves are also the
standard setting for tests of causality: the Shapiro delay of a probe
crossing the wave is the classical counterpart of the eikonal phase, and its
sign constrains the three-graviton couplings \cite{Camanho:2014apa}; the
delay in the fourth-order shock wave of \cite{Campanelli:1995ex} was studied
in \cite{Edelstein:2021jyu}. Finally, the theory of universal and almost
universal spacetimes
\cite{Hervik:2013cla,Hervik:2015mja,Hervik:2017sxs,Kuchynka:2018sbe}
provides the rigorous basis, in any dimension, for the reduction used here:
on Kundt spacetimes of Weyl type N (and, under additional conditions, of
type III) the field equations of any higher-order gravity reduce to
$\sum_n a_n\Box^n S_{\mu\nu}$, with $S_{\mu\nu}$ the traceless Ricci tensor,
plus an algebraic condition.

Here we invert the question. Instead of fixing a theory and computing its
shock wave, we use the shock wave as a filter on gravitational actions and
ask which field equations make the AS geometry nonsingular, what relations
they impose among the Wilson coefficients, and how the answers depend on the
spacetime dimension $D$. For the ansatz \eqref{eq:ppwave}, the exact field
equations of the most general action quadratic in the curvature with
derivative form factors reduce to the linear equation
\begin{equation}
a(\partial_\perp^2)\,\partial_\perp^2 f(x_\perp)
= -16\pi \GN\, p\, \delta^{(D-2)}(x_\perp),
\label{eq:master-intro}
\end{equation}
with $a(\Box)$ the spin-two form factor around flat space [the graviton propagator is $1/[k^2a(-k^2)]$]. Each theory is then a choice of $a$, and
regularity is a condition on its ultraviolet growth.

\begin{figure*}[t]
\includegraphics[width=\textwidth]{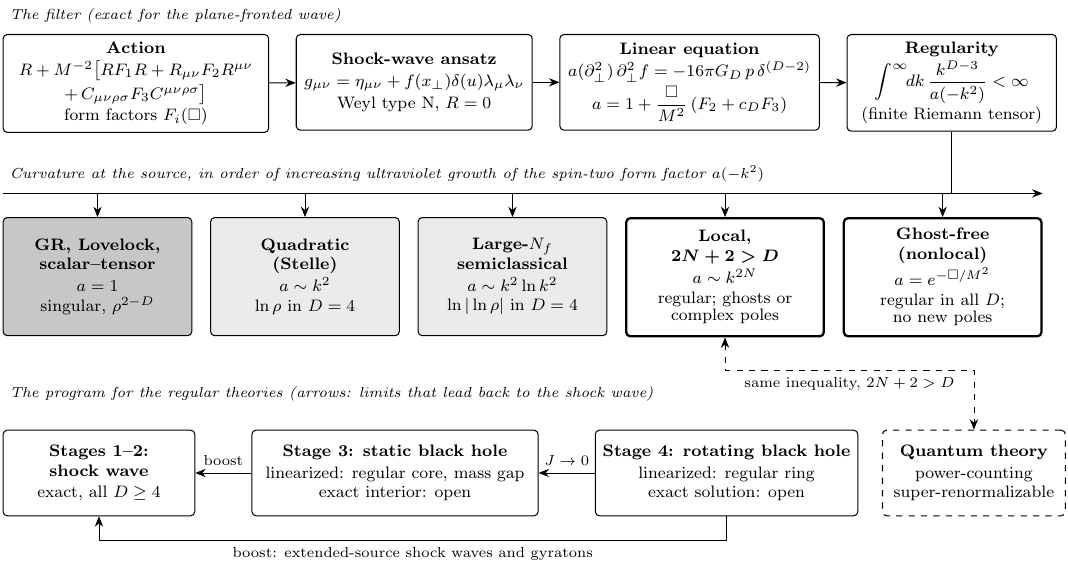}
\caption{Logic of the paper. Top: on the plane-fronted wave the field
equations of any action of the class \eqref{eq:actionD} reduce exactly to a
linear equation for the profile $f$, in which the action enters only through
the spin-two form factor $a(\Box)$; the Riemann tensor at the source is
finite if and only if $a(-k^2)$ grows fast enough in the ultraviolet. Middle:
the resulting classification, in order of increasing ultraviolet growth of
$a$, from singular (dark) through softened (light) to regular (white, thick
frame). Bottom: the four stages of the program; the arrows are the limits
(boosts, vanishing angular momentum) that take the rotating and static
solutions back to shock waves. For local theories the condition for a
regular wave is that of power-counting super-renormalizability
(dashed).\label{fig:logic}}
\end{figure*}

The program has four stages: (1)~the shock wave in $D=4$; (2)~the shock
wave in arbitrary $D$; (3)~static black holes; (4)~rotating black holes,
whose ultrarelativistic limits lead back to stages (1)--(2). Stages
(1)--(2) are solved exactly here; for stages (3)--(4) we review the
linearized results and state the open nonlinear problem.
Figure~\ref{fig:logic} summarizes the logic.

Part of the paper reorganizes known results, so we state which are new.
Section~\ref{sec:D4} rederives in a unified way the known $D=4$ hierarchy
(GR, quadratic gravity \cite{Campanelli:1995ex}, large-$N_f$ semiclassical
gravity \cite{Lousto:1996ep}, and ghost-free IDG \cite{Kilicarslan:2019njc})
and extracts the regularity criterion \eqref{eq:criterion4}. New in
Sec.~\ref{sec:Ddim} are the
closed-form profiles \eqref{eq:fDlocal} of local theories of arbitrary
derivative order in $D$ dimensions and the derivative-order rule
\eqref{eq:rule} (Table~\ref{tab:regularity}); the exactness of the
incomplete-gamma profile \eqref{eq:fDGF}, found in the linearized ghost-free
theory in \cite{Frolov:2015usa}, together with the
Weyl-basis form factor \eqref{eq:aD} and constraint \eqref{eq:constraintD},
which follow from the Riemann-basis results of \cite{Conroy:2015nva}; the
Shapiro delay \eqref{eq:shapiro} of matter probes and the coupling of
graviton probes to the wave (Appendix~\ref{app:probe}), which corrects the
probe equation of \cite{Edelstein:2021jyu}; and the survey of
Sec.~\ref{sec:scope}. The vanishing of the Lovelock contributions
(Sec.~\ref{sec:lovelock}) is known
\cite{Campanelli:1995ex,Oikonomou:2017wtx,Kuchynka:2018sbe,Edelstein:2021jyu}.
Sections~\ref{sec:BH} and \ref{sec:Kerr} are largely reviews of the
linearized static and rotating metrics and of the mass gap
\cite{Biswas:2011ar,Frolov:2015usa,Frolov:2015bia,Frolov:2015bta,Buoninfante:2018xiw},
organized in parallel with the shock-wave analysis and connected to it
through the boosted-Kerr limits
\cite{Lousto:1992th,Balasin:1994tb,Balasin:1995tb} and gyratons
\cite{Frolov:2005in,Boos:2020ccj,Kolar:2021uiu}; new there are the
derivative-order rule \eqref{eq:staticrule} for static sources, the
regularized charged shock wave \eqref{eq:chargedGF}, and the
smoothness argument for the boosted Kerr source.
Section~\ref{sec:discussion} summarizes, relates the rule \eqref{eq:rule} to
power counting, and lists open problems. Appendix~\ref{app:cD} derives $c_D$
by two routes, Appendix~\ref{app:green} collects the Green functions, and
Appendix~\ref{app:probe} derives the coupling of graviton probes. All
closed-form profiles and curvature values were verified numerically
against the defining Fourier integrals.

Our conventions follow \cite{Lousto:1996ep}: units $\hbar=c=1$, signature
$(-,+,\dots,+)$,
$R^{\rho}{}_{\sigma\mu\nu}=\partial_\mu\Gamma^{\rho}_{\nu\sigma}-\dots$,
$R_{\mu\nu}=R^{\rho}{}_{\mu\rho\nu}$, $\Box\equiv g^{\mu\nu}\nabla_\mu\nabla_\nu$
the covariant d'Alembertian, which on the metric \eqref{eq:ppwave} reduces to
the flat transverse Laplacian
$\partial_\perp^2\equiv\delta^{ij}\partial_i\partial_j$ when acting on $H$,
and $\GN$ denotes the $D$-dimensional Newton constant ($G$ in $D=4$). Field
equations are normalized as
$E_{\mu\nu}\equiv G_{\mu\nu}+\dots=8\pi\GN T_{\mu\nu}$.

\section{The four-dimensional problem}
\label{sec:D4}

\subsection{Action, ansatz, and exact reduction}
\label{sec:D4-setup}

We consider the most general parity-invariant, torsion-free gravitational
action quadratic in the curvature with analytic derivative form factors,
\begin{align}
S=\frac{1}{16\pi G}\int \dd^4x\sqrt{-g}\Big[& R
+\frac{1}{\Ms^2}\Big(R\,F_1(\Box)R \nonumber\\
&\qquad+R_{\mu\nu}F_2(\Box)R^{\mu\nu}\nonumber\\
&\qquad+C_{\mu\nu\rho\sigma}F_3(\Box)C^{\mu\nu\rho\sigma}\Big)\Big],
\label{eq:action4}
\end{align}
with
\begin{equation}
F_i(\Box)=\sum_{n=0}^{\infty} f_{i,n}\left(\frac{\Box}{\Ms^2}\right)^{\!n},
\qquad f_{i,n}\ \text{dimensionless},
\label{eq:formfactors}
\end{equation}
where $\Ms$ is the mass scale of the modification. We call $F_1$ and $F_2$
the Ricci-sector form factors and $F_3$ the Weyl-sector one. Constant $F_i$ give quadratic
(fourth-order, Stelle) gravity \cite{Stelle:1977ry}; the full series gives
IDG \cite{Biswas:2011ar,Biswas:2013cha}. The class \eqref{eq:action4}
contains the local expansion of any metric effective action at quadratic
order in the curvature, including the one-loop vacuum polarization terms of
\cite{Campanelli:1995ex,Lousto:1996ep}.

For the $pp$-wave ansatz we write the metric in Kerr--Schild form,
$g_{\mu\nu}=\eta_{\mu\nu}+H\lambda_\mu\lambda_\nu$ with
$\lambda_\mu \dd x^\mu = \dd u$, $\lambda^\mu\lambda_\mu=0$,
$\nabla_\mu\lambda_\nu=0$, and $\lambda^\mu\partial_\mu H=0$. The Riemann
tensor is then exactly linear in $H$,
\begin{align}
R_{\rho\sigma\mu\nu}&=\tfrac12\big(
\lambda_\rho\lambda_\nu\partial_\sigma\partial_\mu H
+\lambda_\sigma\lambda_\mu\partial_\rho\partial_\nu H \nonumber\\
&\quad-\lambda_\rho\lambda_\mu\partial_\sigma\partial_\nu H
-\lambda_\sigma\lambda_\nu\partial_\rho\partial_\mu H\big),
\label{eq:riemann}
\end{align}
of Weyl type N, with nonvanishing components
$R_{iuju}=-\tfrac12\partial_i\partial_jH$. Hence $R=0$,
$R_{\mu\nu}=-\tfrac12\lambda_\mu\lambda_\nu\partial_\perp^2 H$, all
polynomial curvature invariants vanish \cite{Campanelli:1995ex}, and
$\Box^n H = \partial_\perp^{2n}H$ \cite{Kilicarslan:2019njc}. Two facts
follow: (i)~any rank-2 tensor built from the Riemann tensor and its
covariant derivatives is a linear combination of $g_{\mu\nu}$ and
$\mathcal{F}(\partial_\perp^2)R_{\mu\nu}$ with $\mathcal{F}$ analytic, as
proven in $D=4$ in \cite{Lousto:1996ep} and, for almost universal
spacetimes, in any dimension in \cite{Kuchynka:2018sbe}; (ii)~the exact
field equations coincide with the linearized ones
\cite{Kilicarslan:2019njc}. As in \cite{Lousto:1996ep}, products of
curvatures, which would give ill-defined powers of $\delta(u)$, are handled
by working with a smooth $H(u,x_\perp)$ and taking
$H\to f(x_\perp)\delta(u)$ at the end; the limit is well defined because
every surviving term is linear in $H$. The full field equations of
\eqref{eq:action4}, sourced by the null particle
$T_{uu}=p\,\delta(u)\,\delta^{(2)}(x_\perp)$, then reduce to
\begin{equation}
a(\partial_\perp^2)\,\partial_\perp^2 f(x_\perp)
= -16\pi G\, p\,\delta^{(2)}(x_\perp),
\label{eq:master4}
\end{equation}
with the spin-two form factor
\begin{equation}
a(\Box)=1+\frac{\Box}{\Ms^2}\Big[F_2(\Box)+2\,F_3(\Box)\Big].
\label{eq:a4}
\end{equation}
The scalar form factor $F_1$ does not enter, since $R=0$ on
\eqref{eq:ppwave}; for the same reason the coupling $\alpha$ of $R^2$ drops
out in \cite{Campanelli:1995ex}. Equation \eqref{eq:master4} appears in
Eqs.~(2.11)--(2.14) of \cite{Campanelli:1995ex} for constant $F_2$, in
Eq.~(3.7) of \cite{Lousto:1996ep} with a nonanalytic $a(\partial_\perp^2)$,
and in \cite{Kilicarslan:2019njc} with the Weyl-sector coefficient of
\eqref{eq:a4}, the only dimension-dependent one (Sec.~\ref{sec:Ddim},
Appendix~\ref{app:cD}). Since $1/[k^2a(-k^2)]$ is the propagator of the
transverse-traceless graviton around Minkowski space
[Eq.~\eqref{eq:propagatorD}], the shock wave of a matter source probes that
propagator and nothing else.

\subsection{The hierarchy of solutions}
\label{sec:D4-hierarchy}

Passing to Fourier space in the two transverse dimensions,
\begin{equation}
f(\rho)=16\pi G p \int\!\frac{\dd^2k}{(2\pi)^2}\,
\frac{e^{ik\cdot x_\perp}}{k^2\,a(-k^2)},
\label{eq:fourier4}
\end{equation}
defined up to an additive constant (the arbitrary length $\rho_0$ below; a
constant shift of $f$ is undone by $v\to v+{\rm const}\times\theta(u)$), each
theory
corresponds to a choice of $a$:

\emph{(i) General relativity}, $a=1$:
\begin{equation}
f_{\rm GR}(\rho)=-8Gp\,\ln\!\left(\frac{\rho}{\rho_0}\right),
\label{eq:AS}
\end{equation}
the AS profile, with Riemann components
$R_{\rho u\rho u}=-\tfrac12\partial_\rho^2 H$ and
$R_{\hat\phi u\hat\phi u}=-\tfrac{1}{2\rho}\partial_\rho H$ (in an
orthonormal transverse frame) diverging as $\rho^{-2}$
\cite{Campanelli:1995ex}.

\emph{(ii) Quadratic gravity} \cite{Campanelli:1995ex}: constant
$F_2=f_{2,0}\equiv\bar\beta$, $F_3=0$, i.e.\
$a(\Box)=1+\beta\Box$ with $\beta=\bar\beta/\Ms^2$. The absence of tachyons
requires $\beta<0$, so that $a(-k^2)=1+k^2/m_2^2$ with $m_2=(-\beta)^{-1/2}$
the mass of the massive spin-two ghost. Writing $(1+\beta\partial_\perp^2)f=f_{\rm GR}$
reduces the fourth-order problem to a second-order (Bessel) one for
$f-f_{\rm GR}$, with exact solution \cite{Campanelli:1995ex}
\begin{equation}
f(\rho)=-8Gp\left[\ln\!\left(\frac{\rho}{\rho_0}\right)
+K_0(m_2\rho)\right].
\label{eq:CLprofile}
\end{equation}
Since $K_0(x)\simeq-\ln(x/2)-\gamma_E$ at small argument ($\gamma_E$ the
Euler constant), the profile is
finite at the origin, but $\partial_\rho^2 f\sim \ln\rho$, so the Riemann
tensor retains a logarithmic p.p.\ singularity. The solution is nonanalytic in $\beta$ at $\beta=0$ (for $\rho\neq0$ the profile is a vacuum solution of the
fourth-order theory but not of GR), and the homogeneous $I_0(m_2\rho)$ mode
is excluded by the boundary condition at infinity \cite{Campanelli:1995ex}.

\emph{(iii) Large-$N_f$ semiclassical gravity} \cite{Lousto:1996ep}: the
backreaction of the one-loop renormalized energy-momentum tensor of $N_f$
massless scalar fields, in the limit $N_f\to\infty$ with $GN_f$ fixed
(graviton loops suppressed, semiclassical Einstein equations solvable
exactly), gives the nonlocal form factor
\begin{equation}
a(\Box)=1+\Big[\beta(\mu)-A\ln(-\Box/\mu^2)\Big]\Box,
\label{eq:LMa}
\end{equation}
with $A=GN_f/120\pi$ for $N_f$ real scalar fields
(Sec.~\ref{sec:quantum}) and $\mu$ the renormalization scale; the running of
$\beta$ ensures $\mu$-independence, and the form of the logarithm is fixed
by the renormalization group \cite{Lousto:1996ep}. The profile is finite at
the origin and the curvature divergence is softened to the $\ln\ln$ level.
As the infrared part of the quantum form factor, the logarithm can be
neither reproduced nor removed by an analytic choice of $F_i$. At large
distances the quantum correction decays only as $1/\rho^2$, a tail absent in local theories and in theories with entire form factors.

\begin{figure*}[t]
\includegraphics[width=\textwidth]{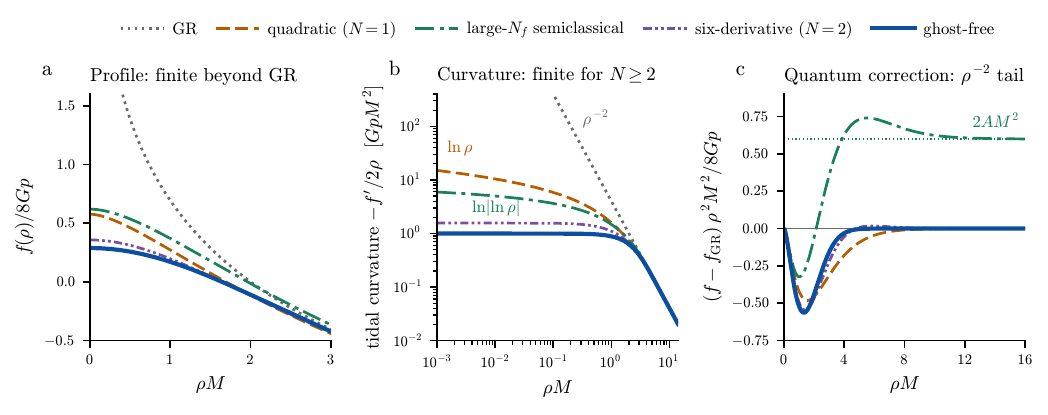}
\caption{Shock wave of a null particle in $D=4$. (a) Profile, with
$\rho_0=2/\Ms$. (b) Tidal component
$R_{\hat\phi u\hat\phi u}=-f'/2\rho$ (coefficient of $\delta(u)$), which at
$\rho=0$ equals the radial one \eqref{eq:Rmax4}. (c) Correction to the GR
profile, multiplied by $\rho^2$. Curves: GR, Eq.~\eqref{eq:AS}; local
theories, Eq.~\eqref{eq:fDlocal} with the truncations $a_N$ of the
exponential form factor for $N=1$ (quadratic gravity, $m_2=\Ms$) and $N=2$
[poles at $m^2=(1\pm i)\Ms^2$]; ghost-free theory,
Eq.~\eqref{eq:Kiliprofile}; large-$N_f$ semiclassical gravity,
Eq.~\eqref{eq:LMa} with $\beta(\mu)=-1/\Ms^2$, $\mu=\Ms$ and $A=0.3/\Ms^2$, a
value chosen for visibility [${\cal A}^*=A\mu^2e^{\beta/A}\simeq0.011$ in the
variables of \cite{Lousto:1996ep}], integrated numerically. The curvature
diverges as $\rho^{-2}$, $\ln\rho$ and $\ln|\ln\rho|$ in GR, quadratic and
semiclassical gravity, and is finite for $N\geq2$, with central values
$\pi/2$ ($N=2$) and $1$ (ghost-free) in units of $Gp\Ms^2$. In (c) the
dotted line is the asymptote of the quantum correction $16GpA/\rho^2$
\cite{Lousto:1996ep}; the classical corrections decay exponentially
(local theories) or as a Gaussian (ghost-free).\label{fig:D4}}
\end{figure*}

\emph{(iv) Ghost-free infinite derivative gravity}
\cite{Biswas:2011ar,Kilicarslan:2019njc}: if $a(\Box)$ is an entire function
with no zeros, the propagator has no pole other than that of the massless
graviton, i.e., no additional degrees of freedom. The
simplest choice is
\begin{equation}
a(\Box)=e^{-\Box/\Ms^2},
\label{eq:aGF}
\end{equation}
realized within \eqref{eq:action4} by
\begin{equation}
F_2(\Box)=-2F_1(\Box)=\frac{e^{-\Box/\Ms^2}-1}{\Box/\Ms^2},\qquad F_3=0,
\label{eq:GFchoice}
\end{equation}
which satisfies the ghost-free condition \eqref{eq:constraint4}.
Equation \eqref{eq:master4}, now
$e^{-\partial_\perp^2/\Ms^2}\partial_\perp^2 f = -16\pi Gp\,
\delta^{(2)}(x_\perp)$, has the exact solution \cite{Kilicarslan:2019njc}
\begin{equation}
f(\rho)=-8Gp\left[\ln\!\left(\frac{\rho}{\rho_0}\right)
-\frac12\,\Ei\!\left(-\frac{\rho^2\Ms^2}{4}\right)\right].
\label{eq:Kiliprofile}
\end{equation}
Since $\Ei(-x)=\gamma_E+\ln x+{\cal O}(x)$, the logarithms cancel at small
$\rho$ and
\begin{align}
f(0)&=4Gp\,\gamma_E \quad (\rho_0=2/\Ms),\nonumber\\
f'(\rho)&=-\frac{8Gp}{\rho}\Big(1-e^{-\rho^2\Ms^2/4}\Big),
\label{eq:Kililimits}
\end{align}
so that $f'\simeq -2Gp\Ms^2\rho$ near the origin. All Riemann components
are bounded, e.g.
\begin{equation}
R_{\rho u\rho u}\big|_{\rho\to0} = -\tfrac12 f''(0)\,\delta(u)
= Gp\,\Ms^{2}\,\delta(u),
\label{eq:Rmax4}
\end{equation}
a limiting curvature $\sim Gp\,\Ms^2$ set by the scale of nonlocality; the
wave remains impulsive in $u$ but is regular in the transverse directions.
In a frame parallelly propagated along a geodesic that crosses the wave at
$x_\perp$, the tidal components along the transverse frame vectors are
$-\tfrac12\dot u^2\,\partial_i\partial_jf(x_\perp)\,\delta(u)$, with
$\dot u$ constant along the geodesic. They are bounded when
$\partial_i\partial_jf$ is, so the p.p.\ singularity of the fourth-order
wave \cite{Campanelli:1995ex} is removed as well. For $\rho\Ms\gg1$ the
correction decays as $e^{-\rho^2\Ms^2/4}$, the Gaussian analogue of the
Yukawa tail $e^{-m_2\rho}$ of \eqref{eq:CLprofile}.

\subsection{Regularity criterion}
\label{sec:D4-criterion}

The hierarchy is explained by an ultraviolet criterion. From
\eqref{eq:fourier4}, using $J_0''(0)=-\tfrac12$ and the boundedness of Bessel
functions, for $a(-k^2)$ without real zeros (no tachyons)
\begin{align}
f(0)\ \text{finite} &\iff \int^{\infty}\!\frac{\dd k}{k\,a(-k^2)}<\infty,
\nonumber\\
\partial_i\partial_j f(0)\ \text{finite (Riemann)} &\iff
\int^{\infty}\!\frac{\dd k\,k}{a(-k^2)}<\infty.
\label{eq:criterion4}
\end{align}
For a local theory with $a$ a polynomial of degree $N$ in $\Box$ ($2N+2$
derivatives), the profile is finite for $N\geq1$ [the quadratic case
\eqref{eq:CLprofile}] and the Riemann tensor for $N\geq2$, i.e., with six or
more derivatives. This turns the factorized equation (3.6) of
\cite{Campanelli:1995ex} into a statement about regularity and is the shock-wave
counterpart of the source-regularization results of
\cite{Giacchini:2018wlf}. A polynomial $a$ has zeros, i.e., massive poles,
which include ghosts or complex-conjugate (Lee--Wick-type) pairs
\cite{Modesto:2016ofr}, whereas the exponential \eqref{eq:aGF} regularizes
the curvature and all its transverse derivatives with only the massless
graviton. Figure~\ref{fig:D4} illustrates the hierarchy, with the local
theories represented by the truncations
$a_N(-k^2)=\sum_{n=0}^{N}(k^2/\Ms^2)^n/n!$ of the exponential \eqref{eq:aGF}:
$N=1$ is quadratic gravity with $m_2=\Ms$, $N=2$ has a complex-conjugate pair
of poles, and $N\to\infty$ is the ghost-free theory. A sequence of local
theories with real masses that approaches the ghost-free theory, with a
regulator scale parametrically below the lightest massive pole, was
constructed in \cite{BoosCarone:2023}; the truncations $a_N$ share this
property, their lightest pole having $|m^2|$ approaching $0.28\,N\Ms^2$ at
large $N$.

\subsection{Identification of the theory}
\label{sec:D4-theory}

Requiring that only the massless transverse-traceless graviton propagate
around flat space constrains the form factors of \eqref{eq:action4}; in
$D=4$ \cite{Biswas:2011ar,Biswas:2013kla},
\begin{equation}
6F_1(\Box)+3F_2(\Box)+2F_3(\Box)=0 ,
\label{eq:constraint4}
\end{equation}
which the choice \eqref{eq:GFchoice} satisfies. Expanding
\eqref{eq:GFchoice},
\begin{equation}
f_{2,n}=\frac{(-1)^{n+1}}{(n+1)!},\qquad
f_{1,n}=\frac{(-1)^{n}}{2\,(n+1)!},\qquad f_{3,n}=0,
\label{eq:wilson}
\end{equation}
i.e., the Ricci-sector Wilson coefficients are inverse factorials. Matching
the lowest one to the quadratic theory of \cite{Campanelli:1995ex},
\begin{equation}
\beta = \frac{f_{2,0}}{\Ms^2}=-\frac{1}{\Ms^2}
\quad\Longleftrightarrow\quad
m_2=(-\beta)^{-1/2}=\Ms :
\label{eq:betaMs}
\end{equation}
the mass of the spin-two ghost of fourth-order gravity becomes the
nonlocality scale of the ghost-free theory, which has no such pole. For the
semiclassical theory \cite{Lousto:1996ep}, a simple model that combines the
infrared logarithm of \eqref{eq:LMa} with an entire ultraviolet completion
is the hybrid $a(\Box)=e^{-\Box/\Ms^2}-A\,\Box\ln(-\Box/\mu^2)$. For
$A\mu^2<e$ it has no zeros at real transverse momenta [$a(-k^2)>0$], keeps
the regularity of the exponential, which dominates in the ultraviolet, and
reproduces the large-distance $1/\rho^2$ quantum corrections of
\cite{Lousto:1996ep}. It is an illustration, not a form factor derived from
a specific theory (Sec.~\ref{sec:quantum}). The shock wave thus selects
theories whose spin-two sector has an entire, zero-free $a(\Box)$ that grows
fast enough in the ultraviolet for \eqref{eq:criterion4} to hold:
exponentially, as in \eqref{eq:aGF}, in which case all transverse
derivatives of the curvature are finite as well, or as a sufficiently high
power, as for the asymptotically polynomial form factors of
\cite{Tomboulis:1997gg,Modesto:2011kw}. The simplest representative is
\eqref{eq:action4} with \eqref{eq:GFchoice}. Local theories with six or more
derivatives are the minimal local ones with a regular shock-wave Riemann
tensor, at the price of ghosts or complex poles.

\section{The $D$-dimensional generalization}
\label{sec:Ddim}

In arbitrary dimension $D$ the action is the $D$-dimensional version of
\eqref{eq:action4},
\begin{align}
S=\frac{1}{16\pi \GN}\int \dd^Dx\sqrt{-g}\Big[& R
+\frac{1}{\Ms^2}\Big(R\,F_1(\Box)R \nonumber\\
&\qquad+R_{\mu\nu}F_2(\Box)R^{\mu\nu}\nonumber\\
&\qquad+C_{\mu\nu\rho\sigma}F_3(\Box)C^{\mu\nu\rho\sigma}\Big)\Big],
\label{eq:actionD}
\end{align}
which we also use in the equivalent Riemann basis, with form factors
$\FR{i}$ multiplying $R^2$, $R_{\mu\nu}R^{\mu\nu}$ and
$R_{\mu\nu\rho\sigma}R^{\mu\nu\rho\sigma}$. The Weyl decomposition
\begin{align}
C_{\mu\nu\rho\sigma}&=R_{\mu\nu\rho\sigma}
-\frac{2}{D-2}\big(g_{\mu[\rho}R_{\sigma]\nu}-g_{\nu[\rho}R_{\sigma]\mu}\big)
\nonumber\\
&\quad+\frac{2}{(D-1)(D-2)}\,R\,g_{\mu[\rho}g_{\sigma]\nu}
\label{eq:weyldecomp}
\end{align}
relates the two bases exactly, since $\Box$ commutes with the metric,
\begin{align}
\FR{3}&=F_3,\qquad
\FR{2}=F_2-\frac{4}{D-2}F_3,\nonumber\\
\FR{1}&=F_1+\frac{2\,F_3}{(D-1)(D-2)} .
\label{eq:basismap}
\end{align}

\subsection{Field equations and the coefficient $c_D$}
\label{sec:Ddim-reduction}

The geometric facts of Sec.~\ref{sec:D4-setup} hold in $D$ dimensions: the
metric \eqref{eq:ppwave} with $D-2$ transverse coordinates has a covariantly
constant null vector, a Riemann tensor \eqref{eq:riemann} of Weyl type N
with vanishing invariants (a VSI spacetime \cite{Pravda:2002us}), and
$\Box^n H=\partial_\perp^{2n}H$. By the theorem on almost universal
spacetimes \cite{Kuchynka:2018sbe}, for any Kundt spacetime of Weyl type N
whose traceless Ricci tensor $S_{\mu\nu}$ is of type N, a class that
contains \eqref{eq:ppwave}, the field-equation tensor of any theory whose
Lagrangian is a polynomial in the Riemann tensor and its covariant
derivatives has the form
\begin{equation}
E_{\mu\nu}=\Lambda_0\, g_{\mu\nu}+\sum_{n\geq0} a_n\,\Box^n S_{\mu\nu},
\label{eq:TNS}
\end{equation}
with constants $\Lambda_0,a_n$ fixed by the theory (for Weyl type III this
holds only under additional conditions on the Weyl tensor; otherwise terms
quadratic in it appear \cite{Kuchynka:2018sbe}). For the series
\eqref{eq:formfactors} the reduction applies term by term. On a flat
background $\Lambda_0=0$ and only the equation along
$\lambda_\mu\lambda_\nu$ survives. We compute the spin-two form factor
$a(\Box)=\sum_n(a_n/a_0)\Box^n$ of \eqref{eq:actionD} by two independent
routes (Appendix~\ref{app:cD}).

\emph{Route A (exact linearization).} Since the curvature is exactly linear
in $H$ and the perturbation $h_{\mu\nu}=H\lambda_\mu\lambda_\nu$ is
transverse-traceless, the exact field equations coincide with the linearized
ones projected on the spin-two channel. The linearized quadratic forms of the
three invariants \cite{Conroy:2015nva} give, for a TT perturbation, the
$D$-independent combination (Riemann basis)
\begin{equation}
a(\Box)=1+\frac{\Box}{\Ms^2}\Big[\FR{2}(\Box)+4\,\FR{3}(\Box)\Big].
\label{eq:aRiemann}
\end{equation}
Converting with \eqref{eq:basismap},
\begin{equation}
\keybox{2}{
a(\Box)=1+\frac{\Box}{\Ms^2}\big[F_2(\Box)+c_D\,F_3(\Box)\big],\quad
c_D=\tfrac{4(D-3)}{D-2}}
\label{eq:aD}
\end{equation}
in the Weyl basis, reproducing $c_4=2$ of \eqref{eq:a4}
\cite{Kilicarslan:2019njc}; $c_3=0$, since the Weyl tensor
vanishes in three dimensions.

\emph{Route B (nonlinear reduction).} The same result follows from the
covariant reduction on the type-N background, using the $D$-dimensional
twice-contracted Bianchi identity, which for $R=0$ reads
$\nabla^\beta C_{\beta\mu\alpha\nu}
=\tfrac{2(D-3)}{D-2}\nabla_{[\alpha}S_{\nu]\mu}$, whence
$\nabla^\alpha\nabla^\beta C_{\beta\mu\alpha\nu}
=\tfrac{D-3}{D-2}\,\Box S_{\mu\nu}$ on the $pp$-wave (Appendix~\ref{app:cD}).
The coefficients computed in \cite{Kuchynka:2018sbe} for quadratic gravity
in arbitrary dimension give $a_1/a_0=\beta$ on a flat background, in our
normalization of the couplings, in agreement with the constant-form-factor
limit of \eqref{eq:aD}.

The master equation in $D$ dimensions is therefore
\begin{equation}
a(\partial_\perp^2)\,\partial_\perp^2 f(x_\perp)
=-16\pi\GN\,p\,\delta^{(D-2)}(x_\perp),
\label{eq:masterD}
\end{equation}
with $\partial_\perp^2$ the flat Laplacian in the $D-2$ transverse
dimensions. The
profile is thus $16\pi\GN p$ times the Green function
${\cal G}_{D-2}$ of $a(\nabla^2)\nabla^2$ in $d=D-2$ Euclidean dimensions
(Appendix~\ref{app:green}; $\nabla^2$ denotes the flat Laplacian in the $d$ dimensions indicated). This dimensional-reduction identity, noted by Frolov
and Zelnikov in the linearized ghost-free theory \cite{Frolov:2015usa}, is
exact here.

\subsection{Ghost-free condition}
\label{sec:Ddim-constraint}

Requiring that no scalar degree of freedom propagate around
$D$-dimensional Minkowski space, i.e., that the full propagator be
\begin{equation}
\Pi(-k^2)=\frac{1}{k^2\,a(-k^2)}
\left(P^{(2)}-\frac{1}{D-2}P^{(0)}_s\right)
\label{eq:propagatorD}
\end{equation}
with $P^{(2)}$ and $P^{(0)}_s$ the spin-two and scalar spin-zero projection
operators, forces the functions $a(\Box)$ and $c(\Box)$ that multiply the spin-two
and spin-zero parts of the linearized field equations
\cite{Conroy:2015nva} (the spin-two and spin-zero sectors below) to
coincide. In the Riemann basis this
constraint is dimension independent \cite{Conroy:2015nva},
\begin{equation}
2\FR{1}(\Box)+\FR{2}(\Box)+2\FR{3}(\Box)=0,
\label{eq:constraintR}
\end{equation}
and by \eqref{eq:basismap} it becomes, in the Weyl basis,
\begin{equation}
2F_1(\Box)+F_2(\Box)+\frac{2(D-3)}{D-1}\,F_3(\Box)=0 ,
\label{eq:constraintD}
\end{equation}
which reduces to \eqref{eq:constraint4} at $D=4$. The simplest ghost-free theory in $D$ dimensions is then \eqref{eq:actionD} with
\begin{equation}
F_2=-2F_1=\frac{e^{-\Box/\Ms^2}-1}{\Box/\Ms^2},\quad F_3=0
\;\Rightarrow\; a=e^{-\Box/\Ms^2},
\label{eq:GFD}
\end{equation}
with the Wilson coefficients \eqref{eq:wilson}; more generally
$a(\Box)=\exp[(-\Box/\Ms^2)^\nu]$ with $\nu=1$ or even (denoted GF$_N$
in \cite{Frolov:2015usa,Frolov:2015bia}; we write $\nu$ and reserve $N$ for
the polynomial degree of local theories). Since only $F_2+c_D F_3$ enters
\eqref{eq:masterD}, the shock wave constrains one function of $\Box$; the
split among $F_1,F_2,F_3$ allowed by \eqref{eq:constraintD} is invisible to
it, though not to graviton probes (Sec.~\ref{sec:shapiro}) or to black holes
(Sec.~\ref{sec:BH}).

\subsection{Exact solutions}
\label{sec:Ddim-solutions}

Fourier inversion of \eqref{eq:masterD} in $d=D-2$ transverse
dimensions gives, for radial profiles,
\begin{equation}
f_D(\rho)=\frac{16\pi\GN p}{(2\pi)^{d/2}\rho^{d/2-1}}
\int_0^\infty\!\dd k\,\frac{k^{d/2-2}\,J_{d/2-1}(k\rho)}{a(-k^2)} ,
\label{eq:hankel}
\end{equation}
with $J_{d/2-1}$ a Bessel function of the first kind. For $d=2$ the
integral is defined up to the additive constant of \eqref{eq:fourier4}.

\emph{(i) Ghost-free theory}, $a(-k^2)=e^{k^2/\Ms^2}$. The heat-kernel
representation (Appendix~\ref{app:green}) gives, for $D>4$,
\begin{equation}
f_D(\rho)=\frac{4\GN p}{\pi^{(D-4)/2}}\;
\frac{\gamma\!\left(\frac{D-4}{2},\frac{\Ms^2\rho^2}{4}\right)}{\rho^{D-4}}
\label{eq:fDGF}
\end{equation}
with $\gamma(\kappa,x)$ the lower incomplete gamma function. This is the
profile obtained in the linearized ghost-free theory by Frolov and Zelnikov
[Eq.~(5.11) of \cite{Frolov:2015usa}]; by \eqref{eq:masterD} it is an exact
solution of the full field equations, as is \eqref{eq:Kiliprofile} in $D=4$
\cite{Kilicarslan:2019njc}. Its limits are
\begin{align}
\rho\Ms\gg1:&\quad
f_D\to \frac{4\GN p\,\Gamma\!\left(\frac{D-4}{2}\right)}
{\pi^{(D-4)/2}}\,\rho^{4-D}
= f_D^{\rm GR}(\rho),
\label{eq:fDIR}\\
\rho\to0:&\quad
f_D(0)=\frac{8\GN p}{(D-4)\,\pi^{(D-4)/2}}
\left(\frac{\Ms}{2}\right)^{D-4},
\label{eq:fD0}
\end{align}
so that at large $\rho$ the higher-dimensional AS profile
\cite{Lousto:1989ha,Lousto:1989sb,Campanelli:1995ex,Eardley:2002re} is recovered up to
Gaussianly small terms, while at the origin the profile is finite and
approaches its maximum quadratically. As $D\to4$, \eqref{eq:fDGF} reproduces
\eqref{eq:Kiliprofile}, the $1/(D-4)$ pole being absorbed into the constant
$\rho_0$ of the two-dimensional Green function.

The curvature is finite everywhere. With
$R_{iuju}=-\tfrac12\partial_i\partial_j H$ and, by isotropy of the regular
core,
\begin{align}
\partial_i\partial_j f_D(0)&=\delta_{ij}\,f_D''(0),\nonumber\\
f_D''(0)&=-\frac{16\GN p}{(D-2)\,\pi^{(D-4)/2}}
\left(\frac{\Ms}{2}\right)^{D-2},
\label{eq:fppD}
\end{align}
the maximal curvature is
\begin{equation}
\big|R_{\rho u\rho u}\big|_{\max}
=\frac{8\GN p}{(D-2)\,\pi^{(D-4)/2}}
\left(\frac{\Ms}{2}\right)^{D-2}\delta(u),
\label{eq:RmaxD}
\end{equation}
of order $\GN\,p\,\Ms^{D-2}\,\delta(u)$, which reduces to \eqref{eq:Rmax4}
at $D=4$. The GF$_\nu$ theories behave in the same way
\cite{Frolov:2015usa}, with closed forms that involve generalized
hypergeometric functions.

\emph{(ii) Local higher-derivative theories.} For a polynomial
$a(-k^2)=\prod_{j=1}^{N}\big(1+k^2/m_j^2\big)$ (derivative order $2N+2$;
nondegenerate masses assumed), partial fractions give
\begin{equation}
\frac{1}{k^2\,a}=\frac{1}{k^2}+\sum_{j=1}^{N}\frac{w_j}{k^2+m_j^2},
\qquad
w_j=-\prod_{i\neq j}\frac{m_i^2}{m_i^2-m_j^2},
\label{eq:partialfractions}
\end{equation}
and the exact profile is the GR term plus a superposition of Yukawa Green
functions in $D-2$ dimensions,
\begin{equation}
\keybox{2}{\begin{aligned}
f_D(\rho)&=f_D^{\rm GR}(\rho)\\
&\quad+\frac{16\pi\GN p}{(2\pi)^{(D-2)/2}}
\sum_{j=1}^{N} w_j
\left(\frac{m_j}{\rho}\right)^{\!\frac{D-4}{2}}
\!K_{\frac{D-4}{2}}(m_j\rho),
\end{aligned}}
\label{eq:fDlocal}
\end{equation}
which generalizes the fourth-order result of \cite{Campanelli:1995ex} to all
$D$ and $N$ [for $N=1$, where $m_1$ is the spin-two mass $m_2$ of
Sec.~\ref{sec:D4-hierarchy}, it reduces to its Eq.~(3.1), and to
\eqref{eq:CLprofile} at $D=4$]. Real $m_j^2>0$ requires Wilson coefficients
of alternating sign (the conditions for the absence of tachyons);
complex-conjugate pairs, as in six-derivative Lee--Wick-type gravity
\cite{Modesto:2016ofr}, give real profiles with damped oscillations. For an
extended source $T_{uu}=\sigma(x_\perp)\delta(u)$ the
solution is the convolution
\begin{equation}
f(x_\perp)=16\pi\GN\!\int\!\dd^{D-2}x'_\perp\,
{\cal G}_{D-2}\big(|x_\perp-x'_\perp|\big)\,\sigma(x'_\perp),
\label{eq:extended}
\end{equation}
with ${\cal G}_{D-2}$ the Green function of Appendix~\ref{app:green}
[Eq.~\eqref{eq:GFlocal} for the local theories, Eq.~\eqref{eq:GFgreen} for
the ghost-free one], which extends the Green formula (3.2) of
\cite{Campanelli:1995ex} to the set of masses $\{m_j\}$ and to any $D$.
Equivalently, as in Eqs.~(3.4)--(3.5) of \cite{Campanelli:1995ex}, $f$ is the
GR shock wave of the effective source
$\sigma_{\rm eff}\equiv a^{-1}(\partial_\perp^2)\,\sigma
=-\partial_\perp^2 f/(16\pi\GN)$,
which for the point particle extends over the scale $1/m_j$, or $1/\Ms$ in
the ghost-free theory, where it is the Gaussian
$p\,(\Ms^2/4\pi)^{(D-2)/2}e^{-\Ms^2\rho^2/4}$. The same Gaussian, with
$2\sqrt{\alpha'\ln s}$ in place of $2/\Ms$ ($\alpha'$ the string slope, $s$
the squared center-of-mass energy), is the effective energy-momentum tensor
of a Planckian-energy string collision, obtained in \cite{Lousto:1992pq} by
matching the Amati--Ciafaloni--Veneziano eikonal $S$-matrix
\cite{Amati:1987wq} to that of the shock wave; it gives
$f-f(0)\propto\rho^2$ below $\sqrt{\alpha'\ln s}$, the AS profile above it,
and no poles in the scattering amplitude. With
$\Ms^{-2}\leftrightarrow\alpha'\ln s$ the
ghost-free profile \eqref{eq:fDGF} is therefore also the shock wave of
string collisions, with a nonlocality scale that grows logarithmically with
the energy. The effective source is the shock-wave version of the method
used to construct black holes of quadratic gravity perturbatively in $\beta$
\cite{Campanelli:1993sm,Economou:1993vz,Campanelli:1994sj}, and of the
description later developed for the Newtonian and black-hole problems in
nonlocal gravity
\cite{Frolov:2015usa,Giacchini:2018wlf,Burzilla:2020utr,Giacchini:2023}. It
also allows the regular shocks to be used as initial data for
general-relativistic evolutions (Sec.~\ref{sec:discussion}), and
\eqref{eq:extended} gives the boosted-Kerr profiles of Sec.~\ref{sec:Kerr}.

\subsection{Regularity, derivative order and dimension}
\label{sec:Ddim-regularity}

\begin{figure*}[t]
\includegraphics[width=\textwidth]{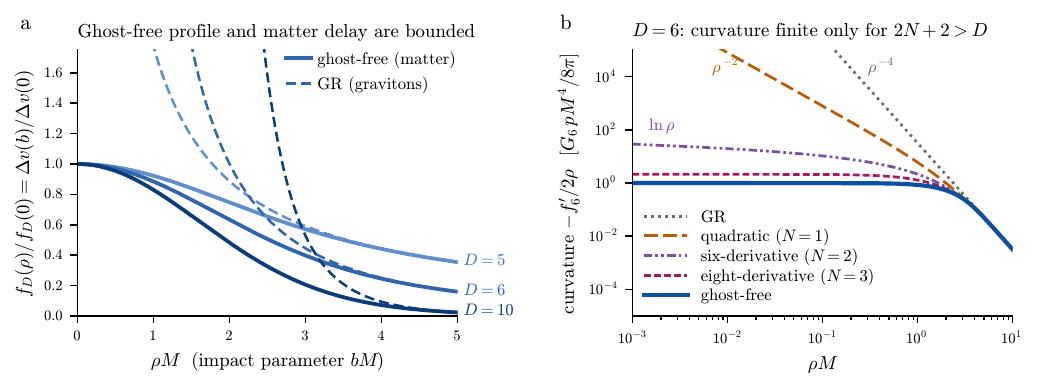}
\caption{(a) Ghost-free profile \eqref{eq:fDGF} (solid) and GR profile
\eqref{eq:fDIR} (dashed) for $D=5$, 6 and 10, in units of the central value
\eqref{eq:fD0}; the ghost-free curve for $D=11$ differs from that for $D=10$
by less than 0.02. By \eqref{eq:shift} the same curves are the Shapiro delay at
impact parameter $b$: that of matter probes for the solid curves
[Eq.~\eqref{eq:shapiro}] and, for $F_3=0$, that of on-shell gravitons for the
dashed ones (Sec.~\ref{sec:shapiro}). (b) Tidal component $-f_6'/2\rho$ in
$D=6$, in units of the ghost-free central value \eqref{eq:RmaxD}, for GR, for
the local theories \eqref{eq:fDlocal} with the truncations $a_N$ of
Fig.~\ref{fig:D4}, and for the ghost-free theory. In agreement with
\eqref{eq:rule} it diverges as $\rho^{-4}$ (GR), $\rho^{-2}$ ($N=1$) and
$\ln\rho$ ($N=2$, the borderline case $2N+2=D$) and is finite for
$N\geq3$.\label{fig:Ddim}}
\end{figure*}

With $d=D-2$ transverse dimensions the criterion \eqref{eq:criterion4}
becomes
\begin{align}
f_D(0)\ \text{finite}&\iff \int^{\infty}\!\dd k\,
\frac{k^{D-5}}{a(-k^2)}<\infty,\nonumber\\
\text{Riemann finite}&\iff \int^{\infty}\!\dd k\,
\frac{k^{D-3}}{a(-k^2)}<\infty,\nonumber\\
\partial_\perp^{2j}\text{Riemann finite}&\iff \int^{\infty}\!\dd k\,
\frac{k^{D-3+2j}}{a(-k^2)}<\infty.
\label{eq:criterionD}
\end{align}
For a local theory of derivative order $2N+2$, i.e., $a\sim k^{2N}$ in the
ultraviolet, this gives the rule
\begin{equation}
\keybox{1}{\begin{aligned}
\text{profile finite}&\iff 2N+2>D-2,\\
\text{Riemann finite}&\iff 2N+2>D.
\end{aligned}}
\label{eq:rule}
\end{equation}
In $D=4$ the fourth-order theory is the borderline case for the
curvature (the logarithmic p.p.\ singularity of \cite{Campanelli:1995ex}),
six derivatives suffice through $D=5$, eight through $D=7$, and twelve are
needed in $D=10$ and $D=11$, the dimensions of superstring theory and of
eleven-dimensional supergravity, while
the exponential form factors \eqref{eq:GFD} regularize the profile, the
Riemann tensor and all its transverse derivatives in every dimension
(Table~\ref{tab:regularity} and Fig.~\ref{fig:Ddim}). The second condition in \eqref{eq:rule} is
also the power-counting condition for super-renormalizability when the
spin-zero sector has the same derivative order as the spin-two sector
(Sec.~\ref{sec:quantum}).

\begin{table}[t]
\caption{Regularity of the gravitational shock wave at the location of the
source, as a function of the derivative order of the (spin-two sector of the)
gravitational Lagrangian and of the spacetime dimension $D$. ``log'' denotes
the borderline logarithmically divergent case. \label{tab:regularity}}
\begin{ruledtabular}
\begin{tabular}{lcc}
Theory ($a\sim k^{2N}$) & profile $f$ finite & Riemann finite \\
\hline
GR ($N=0$) & no ($D\ge4$; log $D=4$) & no \\
quadratic ($N=1$) & $D\le5$ (log $D=6$) & no (log $D=4$) \\
$2N+2$ derivatives & $D<2N+4$ & $D<2N+2$ \\
GF$_\nu$, $a=e^{(k^2/\Ms^2)^\nu}$ & all $D$ & all $D$ (all $\partial^{2j}$) \\
Lovelock & as GR & as GR \\
\end{tabular}
\end{ruledtabular}
\end{table}

\subsection{Lovelock gravity}
\label{sec:lovelock}

Lovelock gravity is the unique polynomial-in-curvature extension of GR with
second-order field equations \cite{Lovelock:1971yv}, and in $D>4$ the Gauss--Bonnet and higher-order densities contribute to
the field equations. It does not regularize the AS singularity, as noted
in Sec.~III of \cite{Campanelli:1995ex} and used in \cite{Edelstein:2021jyu}
(see also \cite{Oikonomou:2017wtx,Kuchynka:2018sbe}); we include the short
argument for completeness. Every Lovelock density beyond the
Einstein--Hilbert term is a polynomial of degree $\geq2$ in the Riemann
tensor, without covariant derivatives, so its contribution to the field
equations is a sum of contractions of at least two Riemann tensors with two
free indices. For the type-N curvature \eqref{eq:riemann} each Riemann
factor carries two null vectors $\lambda$, and any contraction between two
factors involves $\lambda^\mu\lambda_\mu=0$ or
$\lambda^\mu\partial_\mu H=0$, so all such terms vanish. The $uu$ field
equation of any Lovelock theory on \eqref{eq:ppwave} is therefore the
Poisson equation of GR, and the AS metric, with its $\rho^{4-D}$ (or
$\ln\rho$) singularity, remains an exact solution. This agrees with the coefficients of
\cite{Kuchynka:2018sbe}, where the Gauss--Bonnet coupling enters only
multiplied by the background Ricci scalar, and with the result of
\cite{Oikonomou:2017wtx} that $R+F({\cal G})$ gravities reproduce the GR
shock wave. Regularizing the shock thus requires a modified graviton
propagator, i.e., derivative form factors acting on the Ricci or Weyl
tensors, which Lovelock gravity, with second-order equations and the GR
propagator around flat space, does not have. Likewise, the static Lovelock
black holes, from Boulware--Deser \cite{Boulware:1985wk} to the general
Lanczos--Lovelock families \cite{Garraffo:2008hu,Padmanabhan:2013xyr}, have
modified horizons and thermodynamics but retain the curvature singularity at
$r=0$.

\subsection{Shapiro time delay}
\label{sec:shapiro}

A probe crossing the wave at impact parameter $b$ is shifted in the null
coordinate $v$ and refracted. For the metric \eqref{eq:ppwave} a null ray at
fixed $x_\perp$ obeys $\dd v=H\,\dd u$, and the geodesic equation gives
$\dd^2x^i/\dd u^2=\tfrac12\partial_iH$, so that
\cite{Dray:1984ha,Camanho:2014apa}
\begin{equation}
\Delta v=f(b),\qquad
\Delta\!\left(\frac{\dd x^i}{\dd u}\right)=\frac12\,\partial_if(b).
\label{eq:shift}
\end{equation}
For $D>4$, where $f\to0$ at large $\rho$, $\Delta v$ is the Shapiro time
delay. Camanho, Edelstein, Maldacena and Zhiboedov (CEMZ)
\cite{Camanho:2014apa} identified it with the eikonal phase of the $2\to2$
amplitude and proposed its positivity, for every graviton polarization, as a
causality requirement on the three-graviton couplings. The AS wave of GR
satisfies it: by \eqref{eq:fDIR}, $\Delta v=f_D^{\rm GR}(b)>0$ for every
$b>0$, and the divergence of the delay as $b\to0$ is not a violation. In the
theories \eqref{eq:masterD} the delay depends on the probe.

\emph{(i) Matter probes.} Null geodesics, and minimally coupled massless
fields in the eikonal limit, obey \eqref{eq:shift} with the profile of the
theory. For the ghost-free profile \eqref{eq:fDGF} this gives, in $D>4$,
\begin{equation}
\keybox{2}{0<\Delta v(b)=f_D(b)\le f_D(0)
=\frac{8\GN p\,(\Ms/2)^{D-4}}{(D-4)\,\pi^{(D-4)/2}},}
\label{eq:shapiro}
\end{equation}
with $f_D(b)$ monotonically decreasing in $b$ [since
$\gamma(\kappa,x)/x^{\kappa}=\int_0^1 t^{\kappa-1}e^{-xt}\dd t$ decreases in
$x$] and equal to the GR delay up to Gaussianly small terms for $b\Ms\gg1$;
in $D=4$ the same holds for the relative delay between two impact
parameters. The delay is thus positive and bounded by a value set by the
nonlocality scale, the counterpart of the limiting curvature
\eqref{eq:RmaxD}.

\emph{(ii) Graviton probes.} Edelstein \emph{et al.}
\cite{Edelstein:2021jyu} applied the CEMZ criterion to the fourth-order
shock wave \eqref{eq:fDlocal} ($N=1$) in $D>4$ and concluded, from a
transverse-traceless probe equation of the factorized form
$(1+\beta\bar\Box)\bar\Box h_{ij}=0$, with $\bar\Box$ the d'Alembertian of
the wave, that gravitons also experience the delay $f_D(b)$. We find
(Appendix~\ref{app:probe}) that this equation is incomplete: the background
Ricci tensor $R_{uu}=-\tfrac12\partial_\perp^2H$, which does not vanish on
the wave front for $b>0$, contributes the right-hand side of
\eqref{eq:probeQG}. More generally, for $F_3=0$ the on-shell coupling of two
gravitons to the wave is that of GR with $H$ replaced by $a(\Box)H$, for
every polarization [Eq.~\eqref{eq:vertex}]. Since
$a(\partial_\perp^2)f=f^{\rm GR}$ by \eqref{eq:masterD}, graviton probes
experience the delay of the AS wave of GR, $\Delta v=f_D^{\rm GR}(b)$:
positive, polarization independent, and unbounded as $b\to0$. Equivalently,
Ricci-sector form factors do not modify the on-shell
three-graviton vertex and can be removed from tree-level graviton amplitudes
by a field redefinition \cite{Camanho:2014apa,Dona:2015tra}.

The CEMZ criterion is therefore satisfied by GR and by every theory
\eqref{eq:masterD} with $F_3=0$, regular or not, and does not discriminate
among them. The regular theories differ in the bounded delay of matter
probes: in the ghost-free theory [Eq.~\eqref{eq:shapiro}] matter is delayed
less than gravitons by $f_D^{\rm GR}(b)-f_D(b)$, which is Gaussianly small
for $b\Ms\gg1$; for local theories with complex poles the delay is bounded
but need not be monotonic. For $F_3\neq0$ the three-graviton vertex is in
general modified \cite{Camanho:2014apa,Dona:2015tra}, the delay can depend
on the polarization, and the analysis of \cite{Camanho:2014apa} must be
redone, although the background is the same, since only $F_2+c_DF_3$ enters
\eqref{eq:masterD}. The same holds for operators cubic in the Weyl tensor,
which do not contribute to \eqref{eq:masterD} by the argument of
Sec.~\ref{sec:lovelock} but modify the three-graviton vertex
\cite{Camanho:2014apa}.

\subsection{Other classes of gravity theories}
\label{sec:scope}

The reduction \eqref{eq:TNS} covers any theory whose field equations are
built from the metric, its curvature and covariant derivatives. For other
alternatives to GR (reviewed in \cite{Will:2014kxa,Clifton:2011jh}) the
shock wave gives the following. \emph{Scalar--tensor theories}
(Brans--Dicke, Horndeski and its extensions): a null point particle has
$T^\mu{}_\mu=0$ and does not source the scalar; in theories that admit flat
space with a constant scalar, $\phi={\rm const}$ solves its equation and the
shock wave is that of GR with the corresponding $G_{\rm eff}$. Couplings of
the scalar to the Gauss--Bonnet density do not change this, since the
density vanishes on \eqref{eq:ppwave}. As in $F(R)$ gravity
\cite{Oikonomou:2017wtx}, an additional scalar degree of freedom does not help, because the
shock wave excites only the spin-two channel. \emph{Pure Weyl (conformal)
gravity}, with action $\int C^2$ and no Einstein--Hilbert term, has
$a(\Box)\propto\Box$; in $D=4$ the Bach equation on the ansatz reads
$\partial_\perp^4f\propto\delta^{(2)}$, and the profile
$f\propto\rho^2\ln\rho$ is finite but has $\partial_\rho^2f\sim\ln\rho$, the
p.p.\ singularity of fourth-order gravity, and no AS logarithm at large
distances. \emph{Massive gravity} at the Fierz--Pauli level replaces $1/k^2$
by $1/(k^2+m_g^2)$ ($m_g$ the graviton mass), giving
$f\propto K_0(m_g\rho)$ with the $\ln\rho$ core of GR. \emph{Einstein--Cartan theory} has torsion sourced by intrinsic spin
only; for a spinless null particle it reduces to GR, and for a spinning one
the relevant objects are the gyratons of Sec.~\ref{sec:Kerr}.
\emph{Vector--tensor and Einstein-\ae{}ther theories} (and TeVeS) contain a
preferred frame, so the infinite boost that defines the AS limit is not a
symmetry and the question is not well posed. \emph{Non-metric theories}
(nonsymmetric gravity, relativistic MOND variants) are outside the ansatz.
Among metric theories, therefore, only a modification of the spin-two
propagator can regularize the shock.

\section{Static black holes}
\label{sec:BH}

The third stage concerns the Schwarzschild singularity. This section is
largely a review of what is known and what is open; the shock-wave results
enter as the ultrarelativistic limit that any static solution must
reproduce. New are the organization in parallel with Sec.~\ref{sec:Ddim} and
the derivative-order rule \eqref{eq:staticrule} for static sources in $D$
dimensions.

\subsection{Why black holes are harder}
\label{sec:BH-structure}

The black-hole problem differs from the shock-wave problem in three
respects.

\emph{(a) The $pp$-wave simplification is absent.} Schwarzschild is not a
VSI or Kundt spacetime: its invariants do not vanish, its curvature is not
linear in any potential, the field equations of \eqref{eq:actionD} do not
linearize, and the universality theorems do not apply. The ansatz is
nevertheless consistent: Hervik and Ortaggio \cite{Hervik:2019gly} proved
that the static metric
\begin{equation}
\dd s^2=-e^{2\psi(r)}V(r)\,\dd t^2+\frac{\dd r^2}{V(r)}+r^2\dd\Omega^2_{D-2}
\label{eq:staticansatz}
\end{equation}
can be imposed in any metric theory in any dimension, the field equations
reducing to two ordinary differential equations for $\psi$ and $V$, which
for the nonlocal theory are of infinite order and have no known closed-form
solution.

\emph{(b) Ricci-flat metrics remain solutions when $F_3=0$.} As
observed by Li, Modesto and Rachwa{\l} \cite{Li:2015bqa}, if $F_3=0$ every
term of the field equations beyond GR's contains at least one Ricci
tensor, so every Ricci-flat metric (Schwarzschild, Kerr, Myers--Perry)
remains an exact vacuum solution, with its horizon and singularity. The
minimal theory \eqref{eq:GFD} selected by the shock wave therefore still
contains the singular black holes (in local quadratic gravity there are also
static black holes other than Schwarzschild \cite{Lu:2015cqa}). There are
two ways to proceed. (i)~Include a Weyl form factor $F_3\neq0$ satisfying
\eqref{eq:constraintD}; Ricci-flat metrics are then generically not
solutions and the corrected static equations must be solved. Koshelev, Marto
and Mazumdar \cite{Koshelev:2018hpt} argued, order by order in $\Box$, that
no $1/r$ potential can then satisfy the full nonlinear equations inside the
nonlocality scale. Charged black holes separate the two sectors already in
the local theory: Reissner--Nordstr\"om is an exact solution of
$R+\alpha R^2$ but not of the $\beta R_{\mu\nu}R^{\mu\nu}$ theory, where its
corrections were computed perturbatively in $\beta$
\cite{Economou:1993vz,Campanelli:1994sj}. (ii)~Keep $F_3=0$ and ask which
solution collapse selects; according to Frolov \cite{Frolov:2015bta}, the
linearized analysis and the head-on collisions \cite{Frolov:2015usa}
indicate a mass gap for horizon formation and closed apparent horizons
instead of a singular endpoint. The shock wave of a matter source does not
distinguish these alternatives, since only $F_2+c_DF_3$ enters
\eqref{eq:masterD}; the black-hole problem does.

\emph{(c) Both spin sectors matter.} For a massive static source $R\neq0$
and the scalar form factor $F_1$, invisible to the shock wave, contributes.
In $D=4$ a finite Newtonian potential requires four derivatives, but regular
curvature invariants require regular effective sources in both the spin-0
and spin-2 channels, i.e., at least six derivatives in each sector for local
theories \cite{Giacchini:2018wlf}. The constraint \eqref{eq:constraintD}
ties the two sectors, so the choice \eqref{eq:GFD} regularizes both.

\subsection{$D=4$: linearized metric and mass gap}
\label{sec:BH-4d}

The linearized problem is solved and follows the pattern of
Sec.~\ref{sec:D4}. For the theory \eqref{eq:GFchoice} the metric of a point
mass $m$ in isotropic coordinates is
$\dd s^2=-(1+2\Phi)\dd t^2+(1-2\Phi)\dd\bm x^2$ with
\cite{Biswas:2011ar,Edholm:2016hbt,Frolov:2015usa}
\begin{align}
\Phi(r)&=-\frac{Gm}{r}\,\erf\!\left(\frac{\Ms r}{2}\right)\nonumber\\
&\xrightarrow[r\to0]{}\;
-\frac{Gm\Ms}{\sqrt{\pi}}\Big(1-\frac{\Ms^2r^2}{12}+\dots\Big),
\label{eq:erfpot}
\end{align}
finite at the origin, with a regular (de Sitter--like) core of curvature
$\sim Gm\Ms^3$ and bounded invariants. In terms of the effective source
[Eqs.~(3.4)--(3.5) of \cite{Campanelli:1995ex}; developed for this problem
in \cite{Frolov:2015usa,Giacchini:2018wlf,Burzilla:2020utr,Giacchini:2023}],
$\nabla^2\Phi=4\pi G\,\varrho_{\rm eff}$ with
\begin{equation}
\varrho_{\rm eff}(r)=m\left(\frac{\Ms^2}{4\pi}\right)^{3/2}
e^{-\Ms^2 r^2/4},
\label{eq:rhoeff}
\end{equation}
so the $\delta$-source is spread over the scale $1/\Ms$, as for the null
particle. The linearized description is self-consistent, $2|\Phi|<1$
everywhere, if
\begin{equation}
m \lesssim \frac{\sqrt{\pi}}{2}\frac{1}{G\Ms}
=\frac{\sqrt{\pi}}{2}\frac{M_p^2}{\Ms},
\label{eq:massgap}
\end{equation}
with $M_p=G^{-1/2}$ the Planck mass. This is the mass gap of
\cite{Frolov:2015bta,Koshelev:2017bxd,Buoninfante:2018xiw}: in GR a point
source of any mass has a horizon, whereas here black holes can exist only
above a threshold mass of order $M_p^2/\Ms$, separated from $m=0$ by a gap.
Below the threshold the gravitational radius $2Gm$ is smaller than the width
$\sim1/\Ms$ of the effective source \eqref{eq:rhoeff}, the field is weak
everywhere, and the object is a horizonless, nonsingular compact
configuration. Above it $g_{tt}$ of the linearized metric vanishes at a
finite radius, the weak-field expansion fails, and the nonlinear problem of
Sec.~\ref{sec:BH-structure}(b) must be solved. The coefficient in
\eqref{eq:massgap} is that of this static criterion; the thresholds for
apparent-horizon formation in the collapse of null shells
\cite{Frolov:2015bta} and in head-on collisions \cite{Frolov:2015usa} have
the same dependence on $G$ and $\Ms$. For the truncated equation
$a(\Box)G_{\mu\nu}=8\pi G\,T_{\mu\nu}$, which agrees with the field
equations at linear order, the point-mass solution is GR sourced by the
density \eqref{eq:rhoeff} \cite{ModestoMoffatNicolini:2011}, the black hole
of \cite{NicoliniSmailagicSpallucci:2006}: horizons exist only for
$m\geq1.90\,M_p^2/\Ms$, about twice the linearized estimate
\eqref{eq:massgap}, and the temperature has a maximum $0.015\,\Ms$ and
vanishes at the threshold. The same behavior appears at one
loop in GR: with the back reaction of quantum fields on the Schwarzschild
geometry, the black-hole temperature reaches a maximum and vanishes at a mass
of order $M_p$ when the graviton contribution dominates, which suggests a
zero-temperature remnant \cite{LoustoSanchez:1988}. In local
theories four derivatives give a finite potential but singular invariants,
and six or more, in both spin sectors, give regular invariants
\cite{Giacchini:2018wlf,BoosCarone:2023}. In $D=4$ this coincides with the counting of
Table~\ref{tab:regularity} for the shock wave, which is special to even
dimensions (Sec.~\ref{sec:BH-Dd}).

\subsection{$D$ dimensions}
\label{sec:BH-Dd}

The linearized analysis extends to arbitrary $D$
\cite{Frolov:2015usa,Frolov:2015bia}; we summarize it in our notation. In
the theory \eqref{eq:GFD} the harmonic-gauge equations are
$a(\Box)\Box\bar h_{\mu\nu}=-16\pi\GN T_{\mu\nu}$, with
$\bar h_{\mu\nu}=h_{\mu\nu}-\tfrac12\eta_{\mu\nu}h$ the trace-reversed
perturbation. For a point mass,
$T_{\mu\nu}=m\,\delta^0_\mu\delta^0_\nu\,\delta^{(D-1)}(\bm x)$,
$\bar h_{00}$ is $16\pi\GN m$ times the Green function ${\cal G}_{D-1}(r)$
of $a(\nabla^2)\nabla^2$ in $d=D-1$ spatial dimensions
[Eq.~\eqref{eq:GFgreen}], and the metric is
\begin{equation}
\dd s^2=-\big[1+2\Phi_D(r)\big]\dd t^2
+\Big[1-\frac{2\Phi_D(r)}{D-3}\Big]\dd\bm x^2,
\label{eq:BHmetricD}
\end{equation}
with \cite{Frolov:2015usa}
\begin{equation}
\Phi_D(r)=-\frac{2(D-3)}{D-2}\,
\frac{\GN m}{\pi^{(D-3)/2}}\;
\frac{\gamma\!\left(\frac{D-3}{2},\frac{\Ms^2r^2}{4}\right)}{r^{D-3}}
\label{eq:PhiD}
\end{equation}
[at $D=4$, $\gamma(\tfrac12,x^2)=\sqrt{\pi}\,\erf(x)$ gives
\eqref{eq:erfpot}]. As in \eqref{eq:fDIR}--\eqref{eq:fD0}, for $r\Ms\gg1$ it
reduces to the Tangherlini potential $\propto r^{3-D}$ up to Gaussianly
small corrections, and at the origin
\begin{equation}
\Phi_D(0)=-\frac{4}{D-2}\,
\frac{\GN m}{\pi^{(D-3)/2}}\left(\frac{\Ms}{2}\right)^{D-3},
\label{eq:PhiD0}
\end{equation}
with $\Phi_D(r)-\Phi_D(0)\propto r^2$, a regular de Sitter--like core of
curvature $\sim \GN m\,\Ms^{D-1}$ sourced by the Gaussian effective density
$\varrho_{\rm eff}(r)=m\,(\Ms^2/4\pi)^{(D-1)/2}e^{-\Ms^2r^2/4}$ that
generalizes \eqref{eq:rhoeff}. The condition $2|\Phi_D(0)|<1$ gives the
$D$-dimensional mass gap $\GN m\Ms^{D-3}\lesssim1$: since the source cannot
be localized below $1/\Ms$, a horizon forms only when the gravitational
radius $(\GN m)^{1/(D-3)}$ exceeds that scale. For GF$_\nu$ the closed forms
involve generalized hypergeometric functions with the same behavior
\cite{Frolov:2015usa}. The shock profile and the static potential are the
same function in different dimensions,
$f_D=16\pi\GN p\,{\cal G}_{D-2}$ and $\Phi_D\propto{\cal G}_{D-1}$. This is
the Frolov--Zelnikov identity of Sec.~\ref{sec:Ddim-reduction}: the
ultrarelativistic boost trades one spatial dimension for the null direction,
and the boosted $D$-dimensional regular source reproduces the regular shock
\eqref{eq:fDGF} \cite{Frolov:2015usa}.

For local theories the same shift of dimension changes the derivative-order
rule. The static Green function is that of $d=D-1$ dimensions, and the
counting that led to \eqref{eq:rule} now gives
\begin{equation}
\keybox{1}{\begin{aligned}
\text{potential finite}&\iff 2N+2>D-1,\\
\text{curvature finite}&\iff 2N+2>D+1,
\end{aligned}}
\label{eq:staticrule}
\end{equation}
the second condition referring to the tidal tensor
$\partial_i\partial_j\Phi$, with both spin sectors of derivative order
$2N+2$. Since $2N+2$ is even, \eqref{eq:staticrule} and \eqref{eq:rule}
select the same $N$ in even $D$ (in $D=4$, four derivatives for a finite
potential and six for regular invariants \cite{Giacchini:2018wlf}), whereas
in odd $D$ the static source requires one more power of $\Box$ than the
shock wave (for a regular curvature, eight derivatives instead of six in
$D=5$, and fourteen instead of twelve in $D=11$). We verified
\eqref{eq:staticrule} numerically with the Green functions
\eqref{eq:GFlocal} for $D\le10$.

Few nonlinear results are known. The entropy of a static, spherically
symmetric horizon in the theory \eqref{eq:actionD} with
\eqref{eq:constraintD} is given by the area law alone \cite{Conroy:2015nva}
(for local quadratic gravity the Wald entropy of the charged black hole
departs from $A/4$ nonlinearly in $\beta$
\cite{Economou:1993vz,Campanelli:1994sj}); the head-on collision of two
regular shocks forms a (two-branch) apparent horizon only above a critical
energy $E\sim(\GN\Ms^{D-3})^{-1}$ in every $D$ \cite{Frolov:2015usa}; and
the static ansatz \eqref{eq:staticansatz} is consistent in any theory
\cite{Hervik:2019gly}. One can iterate in $\GN m$ with the smooth kernels
${\cal G}_{D-1}$, but it has not been established that regularity is
preserved order by order. An expansion in $\beta$ around the GR solution was
carried out for local quadratic gravity, to third order for the charged
black hole, in \cite{Campanelli:1993sm,Campanelli:1994sj}: the corrections
alternate in sign, no pattern leading to a resummation emerged, and the
scheme is valid only for $r_H^2\gg Q\sqrt{-\beta}$ ($r_H$ the horizon
radius, $Q$ the charge), so it cannot address the singularity at $r=0$. In
contrast with the shock wave, neither expansion truncates and no resummation
is known. The exact interior and the fate of $r=0$ remain open
(Sec.~\ref{sec:discussion}).

\section{The rotating case}
\label{sec:Kerr}

The fourth stage adds angular momentum. This section is also largely a
review; new are the regularized charged shock wave \eqref{eq:chargedGF} and
the smoothness argument for the boosted Kerr source. Two limits are
tractable: the linearized stationary one, and the ultrarelativistic one,
which leads back to the extended-source shock waves and gyratons of
Secs.~\ref{sec:D4}--\ref{sec:Ddim}. The exact rotating problem has the
difficulties of Sec.~\ref{sec:BH-structure} and, in addition, no spherical
symmetry.

\subsection{$D=4$: linearized metrics and the smeared ring}
\label{sec:Kerr-4d}

At linear order in $G$ the stationary metric of a spinning source follows
from the convolution that gave \eqref{eq:erfpot}: each Kerr multipole is
smeared by the Gaussian effective source (for the local theory, the
first-order $\beta$ corrections to Kerr--Newman are in
\cite{Economou:1993vz}). For the mass and
angular-momentum multipoles \cite{Buoninfante:2018xiw},
\begin{align}
h_{00}&=-2\Phi(r)=\frac{2Gm}{r}\,\erf\!\left(\frac{\Ms r}{2}\right),
\nonumber\\
h_{0i}&=\frac{2G}{r^3}\,\epsilon_{ijk}\,x^j J^k
\left[\erf\!\left(\frac{\Ms r}{2}\right)
-\frac{\Ms r}{\sqrt{\pi}}\,e^{-\Ms^2r^2/4}\right],
\label{eq:framedrag}
\end{align}
with $J^k$ the angular momentum. The bracket vanishes as $(\Ms r)^3$ at the
origin, so the frame dragging is finite everywhere, the ring singularity is
replaced by a regular rotating core of size $\sim1/\Ms$, and, below the mass
gap, neither a horizon nor an ergoregion forms \cite{Buoninfante:2018xiw}.
Beyond the leading multipoles, the full linear solution is the convolution
with the kernel ${\cal G}_3$ of the distributional Kerr--Schild source of
the Kerr solution found by Balasin and Nachbagauer \cite{Balasin:1993kf} (a
disc with a ring boundary); to our knowledge this computation has not been
carried out.

\subsection{Boosted Kerr and gyratons}
\label{sec:Kerr-boost}

The boost of Kerr at fixed energy leads back to
Secs.~\ref{sec:D4}--\ref{sec:Ddim}. The limit was first obtained by boosting
the metric \cite{Lousto:1992th,Ferrari:1990tzs} and later, free of
regularization ambiguities, by boosting the distributional energy-momentum
tensor using the Kerr--Schild structure \cite{Balasin:1994tb}. For a boost
along the symmetry axis at fixed $p=\gamma m$ and Kerr parameter $a_K$, the
geometry is a $pp$-wave \eqref{eq:ppwave} whose source is supported on the
disc $\rho\leq a_K$ of the transverse plane, with the AS logarithm for
$\rho>a_K$ (boosts in arbitrary directions are treated in
\cite{Balasin:1995tb}; the analogous limits of dilaton black holes, in which
the scalar hair disappears, in \cite{Cai:1998ii}). In the regular theories
the corresponding profile is the convolution \eqref{eq:extended} of the
Balasin--Nachbagauer source $\sigma_{\rm BN}(\rho;a_K)$ with the Green
function ${\cal G}_2$. In the ghost-free theory it is regular: expanding
$\Ei(-x)=\gamma_E+\ln x+\sum_{l\geq1}(-x)^l/(l\,l!)$ in
\eqref{eq:Kiliprofile}, the logarithms cancel and ${\cal G}_2(\rho)$ is a
real-analytic function of $\rho^2$ [as is \eqref{eq:GFgreen} in higher
dimensions], and the convolution of a compactly supported distribution, such
as $\sigma_{\rm BN}$ with its singular layer on the ring $\rho=a_K$, with a
$C^\infty$ kernel is $C^\infty$. The profile and every Riemann component are
therefore smooth and bounded, with a maximal curvature set by $\Ms$ and
$a_K$, and the distributional subtleties of the metric-boosting route
\cite{Lousto:1992th,LoustoSanchez:1994} do not arise. It is a conjecture,
however, that this profile, built on the source of the boosted Kerr solution
of GR \cite{Balasin:1994tb,Balasin:1995tb}, is the ultrarelativistic limit
of the unknown exact rotating solution of the nonlocal theory, i.e., that
the boost commutes with the form factor beyond linear order. At the
linearized level it does, and the conjecture can be tested once the
stationary problem of Sec.~\ref{sec:Kerr-4d} is solved beyond the leading
multipoles.

Charge is treated in the same way. The ultrarelativistic limit of the
Reissner--Nordstr\"om and Kerr--Newman geometries at fixed $p=\gamma m$ and
$p_e=\gamma^{1/2}Q$ ($Q$ the charge)
\cite{Lousto:1989ha,Lousto:1992th} adds to the AS profile a term $-\tfrac{3\pi}{2}Gp_e^2/\rho$, generated by
the electromagnetic energy density $\propto\rho^{-3}$ of the boosted
charge, which is more singular than the logarithm and quadruples the number
of poles of the scattering amplitude. With minimally coupled Maxwell fields
the source is unchanged, since the null field of the boosted charge and its
$T_{uu}$ do not depend on $H$ (the non-integrable $\rho^{-3}$ density being
defined through its Fourier transform);
$\int\dd^2k\,e^{ik\cdot x}/k$ acquires the factor
$1/a(-k^2)$, and for the ghost-free theory
\begin{equation}
\keybox{2}{\frac{1}{\rho}\;\longrightarrow\;
\frac{\sqrt{\pi}\,\Ms}{2}\,e^{-\Ms^2\rho^2/8}\,
I_0\!\left(\frac{\Ms^2\rho^2}{8}\right),}
\label{eq:chargedGF}
\end{equation}
with $I_0$ the modified Bessel function of the first kind. The right-hand
side is finite at the origin, where it equals $\sqrt{\pi}\Ms/2$ (curvature
$\propto Gp_e^2\Ms^3$), and returns to $1/\rho$ for $\rho\Ms\gg1$. For
local theories the charged term has a finite Riemann tensor under the same
condition $N\geq2$ as the neutral one. As in GR, the charged term is
repulsive.

When the boost keeps angular momentum in the metric and not only in the
shape of the source, the limits are gyratons \cite{Frolov:2005in},
$pp$-waves of Weyl type III with a cross term $J(\rho)\,\dd u\,\dd\phi$. In
$D=4$ exact results exist: Kol\'a\v{r} \emph{et al.} \cite{Kolar:2021uiu}
solved the decoupled type-III field equations of Stelle gravity and IDG and
found gyratons with $J={\cal O}(\rho^2)$ and $H={\cal O}(1)$ on the axis,
regular without smearing the source, which reduce to the Bessel-$K$ and
$\Ei$ profiles in the nonrotating limit.

\subsection{$D$ dimensions}
\label{sec:Kerr-Dd}

In $D$ dimensions Kerr is replaced by Myers--Perry \cite{Myers:1986un}, with
up to $\lfloor(D-1)/2\rfloor$ angular momenta. At the linearized stationary
level the smearing of each multipole proceeds as in \eqref{eq:framedrag}
with the Green functions ${\cal G}_{D-1}$; the ultrarelativistic limits are
the higher-dimensional gyratons, whose linearized ghost-free metrics were
obtained by boost and Penrose limit in \cite{Boos:2020ccj}. The exact
$D$-dimensional analogue of \cite{Kolar:2021uiu} is missing. For Kundt
backgrounds of Weyl type III the reduction of \cite{Kuchynka:2018sbe}
contains, in general, terms quadratic in the Weyl tensor in addition to
\eqref{eq:TNS}; the type-III master operators for \eqref{eq:actionD} can be
computed by the two routes that fixed $c_D$. As in $D=4$, one expects the
angular sector to be governed by the same $a(\Box)$ acting on a vector
Laplacian.

\section{Discussion}
\label{sec:discussion}

We used the shock wave as a filter on gravitational dynamics, instead of
computing the shock wave of a given theory as in
\cite{Campanelli:1995ex,Lousto:1996ep}. Since the $pp$-wave ansatz reduces
the exact field equations of any theory in the class \eqref{eq:TNS} to the
linear equation \eqref{eq:masterD}, the filter acts on the spin-two form
factor $a(\Box)$. In $D=4$, GR is excluded (curvature $\sim\rho^{-2}$);
fourth-order gravity is the borderline case (finite profile, logarithmic
p.p.\ singularity \cite{Campanelli:1995ex}); large-$N_f$ semiclassical
gravity softens the divergence without removing it \cite{Lousto:1996ep};
local theories with six or more derivatives are the minimal local ones with
finite curvature, at the price of ghosts or complex poles; and ghost-free
IDG, with $a=e^{-\Box/\Ms^2}$ and Wilson coefficients \eqref{eq:wilson},
has the regular wave \eqref{eq:Kiliprofile} \cite{Kilicarslan:2019njc}. In
$D$ dimensions we obtained the spin-two form factor \eqref{eq:aD} with
$c_D=4(D-3)/(D-2)$, the ghost-free condition \eqref{eq:constraintD}, the
closed-form profiles \eqref{eq:fDlocal} of the local theories, the exactness
of the ghost-free profile \eqref{eq:fDGF} of \cite{Frolov:2015usa}, and the
limiting curvature \eqref{eq:RmaxD}. This completes stages (1) and (2).

Regularity of the shock wave depends only on the spin-two propagator: a
local theory has a finite Riemann tensor if and only if its derivative order
exceeds the spacetime dimension [Eq.~\eqref{eq:rule}], exponential form
factors regularize it in all dimensions, and theories that do not improve the
ultraviolet behavior of the propagator (Lovelock, scalar--tensor, massive
and Einstein--Cartan gravity; Sec.~\ref{sec:scope}) retain the singular wave.
The Shapiro delay depends on the probe: matter crossing the ghost-free wave
has the positive, monotonic and bounded delay \eqref{eq:shapiro}, while
on-shell gravitons couple to $a(\Box)H=H_{\rm GR}$ and have the delay of GR
(Appendix~\ref{app:probe}). The causality criterion of
\cite{Camanho:2014apa} is satisfied but does not select among theories with
$F_3=0$; with Ricci-sector form factors only, the tree-level interactions of
on-shell gravitons are those of GR \cite{Dona:2015tra}, and the
regularization resides in the coupling of matter to the metric. Finally, the
regular wave is the GR shock wave of a Gaussian effective source, the one
generated by string collisions \cite{Lousto:1992pq,LoustoSanchez:1994}, so
the same geometry arises independently of the action used here, and it can
be evolved numerically within GR.

For the black-hole stages (3) and (4) the established results are the
consistency of the static ansatz in any theory \cite{Hervik:2019gly}; the
linearized regular metrics \eqref{eq:erfpot}, \eqref{eq:PhiD},
\eqref{eq:framedrag} with their Gaussian effective sources; the mass gap
\eqref{eq:massgap}, for static sources and in head-on collisions of regular
shocks \cite{Frolov:2015bta,Frolov:2015usa}; the fact that Ricci-flat black holes remain exact solutions when only
Ricci-sector form factors are present \cite{Li:2015bqa}; and the
exact regular gyratons in $D=4$ \cite{Kolar:2021uiu}. The exact nonlinear
interior remains open; any proposal must reproduce \eqref{eq:fDGF} in the
ultrarelativistic limit and respect the mass gap. The following problems are
well defined.

(i) \emph{Exact $D$-dimensional gyratons.} The type-III reduction of
\cite{Kuchynka:2018sbe}, with its terms quadratic in the Weyl tensor, keeps
the problem tractable, and the two-route method of Appendix~\ref{app:cD}
that fixed $c_D$ applies.

(ii) \emph{Boosted Kerr in the regular theories.} The convolution
\eqref{eq:extended} with the Balasin--Nachbagauer disc source
\cite{Balasin:1994tb,Balasin:1995tb}, and a test of the commutation of boost
and form factor against the metric-boosting route of
\cite{Lousto:1992th,LoustoSanchez:1994}.

(iii) \emph{Scattering.} With regular
profiles the shift and refraction \eqref{eq:shift} of geodesics crossing the
wave and the eikonal $S$-matrix of matter are finite at zero impact
parameter, and the scattering analysis
of \cite{Campanelli:1995ex,Balasin:2018lqz} can be repeated for
\eqref{eq:Kiliprofile} and \eqref{eq:fDGF}. Since the curvature of the
regular profiles is bounded also in parallelly propagated frames
(Sec.~\ref{sec:D4-hierarchy}), the string-excitation criterion of Horowitz
and Steif \cite{Horowitz:1990sr} can be applied to them.

(iv) \emph{Collision of two regular shocks.} In GR the collision of two AS
waves has been studied by three methods \cite{Cardoso:2012qm}: the
trapped surface that forms below a critical impact parameter
\cite{Eardley:2002re,Yoshino:2002tx,Yoshino:2005hi}; the perturbative
expansion in the future light cone of the collision, in four
\cite{DEath:1992hb} and higher \cite{Herdeiro:2011ck} dimensions; and
numerical relativity, which has determined the threshold of black-hole
formation and the radiated energy in ultrarelativistic collisions of compact
objects and black holes
\cite{Sperhake:2008ga,Choptuik:2009ww,East:2012mb,Healy:2025cms}. In the
ghost-free theory the linearized head-on collision \cite{Frolov:2015usa}
exhibits the mass gap, but the nonlinear evolution is open, and for
higher-derivative field equations a well-posed initial-value formulation is
not available \cite{Cardoso:2012qm}. The effective source of
Sec.~\ref{sec:Ddim-solutions} avoids this obstacle: the regular profile of
any theory in the class \eqref{eq:masterD} is the GR shock wave generated by
$\sigma_{\rm eff}$, so the collision can be posed as an initial-value problem
of GR with smooth Gaussian null sources of width $1/\Ms$. Such evolutions
also test, as a function of the ratio of that width to the gravitational
radius, the expectation that the structure of the colliding objects is
hidden behind the common horizon \cite{Choptuik:2009ww,Cardoso:2012qm}. We
are evolving this configuration with full numerical relativity to study the
critical formation of the final black hole and the dependence of the
threshold energy on $\Ms$, and will report on it elsewhere.

\subsection{Quantum considerations}
\label{sec:quantum}

The Riemann-finiteness criterion
\eqref{eq:criterionD}, $\int^\infty\dd k\,k^{D-3}/a(-k^2)<\infty$, is the
condition that the $D$-dimensional Euclidean propagator
$\int\dd^Dk\,e^{ik\cdot x}/[k^2a(-k^2)]$ be finite at coincident points.
This suggests a relation to ultraviolet finiteness but does not imply it,
because the graviton vertices also grow with the momenta. For a local theory
with $2N+2$ derivatives in both spin sectors the propagators scale as
$k^{-(2N+2)}$ and the vertices as $k^{2N+2}$, and the superficial degree of
divergence of an $L$-loop diagram is bounded by
\cite{Stelle:1977ry,Asorey:1996hz,Dona:2015tra}
\begin{equation}
\omega=2N+2-(2N+2-D)\,L .
\label{eq:powercounting}
\end{equation}
The condition \eqref{eq:rule} for a finite shock-wave curvature, $2N+2>D$,
is therefore that of power-counting super-renormalizability, not of
finiteness: divergences remain at low loop orders, e.g., up to three loops
for six-derivative gravity in $D=4$ \cite{Asorey:1996hz,Rachwal:2021bgb}.
The borderline case $2N+2=D$, where the curvature diverges logarithmically,
is the renormalizable one, Stelle's theory in $D=4$ \cite{Stelle:1977ry}.
Since the shock wave probes only the spin-two sector, \eqref{eq:rule} is a
necessary condition for power-counting super-renormalizability; it is
sufficient when the spin-zero sector is of the same derivative order, as it
is when the constraint \eqref{eq:constraintD} holds.
The correspondence extends to the nonlocal theories with asymptotically
polynomial entire form factors of Tomboulis and Modesto
\cite{Tomboulis:1997gg,Modesto:2011kw}, to which \eqref{eq:rule} applies
with $N$ the asymptotic degree; for the exponential \eqref{eq:aGF} the
vertices grow as fast as the propagator decays and the power counting is
inconclusive \cite{Talaganis:2014ida}. The known caveats of the nonlocal
theories (the definition of $e^{-\Box/\Ms^2}$ in Lorentzian signature,
perturbative unitarity \cite{Pius:2016jsl}, microscopic acausality at the
scale $1/\Ms$, and the
initial-value problem) do not affect the classical statements made here.

The reduction \eqref{eq:TNS} also constrains the quantum effective action.
Covariant nonlocal invariants of third and higher order in the curvature,
i.e., the Barvinsky--Vilkovisky terms of covariant perturbation theory
\cite{Barvinsky:1990up,Barvinsky:1993en,Barvinsky:1994cg,Barvinsky:1994hw},
involve at least two mutual contractions of type-N curvatures and, by the
argument of Sec.~\ref{sec:lovelock}, do not contribute to the field
equations on \eqref{eq:ppwave} (see \cite{Alvarez:2024uqs} for gravitons on
plane waves at one loop). The theorem of \cite{Kuchynka:2018sbe} is proven
for tensors polynomial in the curvature and its derivatives; for nonanalytic
form factors, such as $\ln(-\Box)$ or inverse powers of $\Box$, the argument
is formal. In a spectral representation
$F(\Box)=\int\dd m'^2\,w(m'^2)/(m'^2-\Box)$, each massive Green function maps
tensors of the form $\lambda_\mu\lambda_\nu\,\varphi(u,x_\perp)$ into
tensors of the same form, since $\lambda_\mu$ is covariantly constant and
$\partial_v$ is a Killing vector, but a proof that controls the boundary
conditions of the nonlocal operators is beyond the scope of this paper. With
this proviso, the quantum-corrected shock wave obeys \eqref{eq:masterD} with
$a(\Box)$ the full two-point form factor, understood for the gauge- and
parametrization-independent Vilkovisky--DeWitt effective action
\cite{Giacchini:2020dhv}. The one-loop result of \cite{Lousto:1996ep} is its
leading term in the $1/N_f$ expansion. The constant in \eqref{eq:LMa},
$A=GN_f/120\pi$, follows from the coefficient $1/1920\pi^2$ of
$R_{\mu\nu}\ln(-\Box/\mu^2)R^{\mu\nu}$ in the one-loop effective action
of a real scalar field \cite{Barvinsky:1993en,Dalvit:1994gf}; Eq.~(3.7) of
\cite{Lousto:1996ep} quotes half this value, which does not affect the
results obtained there. In general $D$ the massless one-loop
nonanalyticity of $a$ is $\Box(-\Box)^{(D-4)/2}$, multiplied by
$\ln(-\Box/\mu^2)$ in even dimensions. The infrared part of the form factor
is thus calculable, while the ultraviolet part depends on the completion;
the hybrid form factor of Sec.~\ref{sec:D4-theory} is a model that combines
the two, not a derived result.

Exponential form factors of the type \eqref{eq:aGF} arise in string field
theory and $p$-adic string models \cite{Biswas:2005qr}. The uniqueness of the
form factor, its nonperturbative definition and unitarity remain open, and
the theories considered here should be regarded as effective descriptions
whose classical sector is singularity free where exact or linearized
solutions exist. In shocks, gyratons, linearized stars and linearized Kerr
the source is spread over the nonlocality scale, with a limiting curvature
$\sim\GN\,p\,\Ms^{D-2}\delta(u)$ for the shock wave and
$\sim\GN\,m\,\Ms^{D-1}$ for the static source.

\acknowledgments
The author thanks the anonymous referee for a careful reading of the
manuscript and for comments that corrected several statements and led to the
analysis of Appendix~\ref{app:probe}.
The author gratefully acknowledges support from NSF awards
AST-2319326, PHY-2207920, and PHY-2513442.
Generative AI tools (Claude/Fable 5.2) were used to assist in editing and
organizing the text in this paper, in checking its consistency and
formatting, and in the symbolic computations of
Appendix~\ref{app:probe}. The author directed the
work, reviewed the entire paper, and is responsible for it.
\appendix

\section{The coefficient $c_D$ by two routes}
\label{app:cD}

\emph{Route A (exact linearization).} For $h_{\mu\nu}=H\lambda_\mu\lambda_\nu$, $h^\mu{}_\mu=0$ and
$\partial^\mu h_{\mu\nu}=(\lambda^\mu\partial_\mu H)\lambda_\nu=0$: the
perturbation is exactly transverse-traceless and the exact curvature
\eqref{eq:riemann} coincides with its linearized expression, so it suffices
to evaluate the Riemann-basis quadratic action on a TT
perturbation. Using the linearized tensors
$R^{(1)}_{\mu\nu\rho\sigma}$, $R^{(1)}_{\mu\nu}=-\tfrac12\Box h_{\mu\nu}$,
$R^{(1)}=0$ and integrating by parts, the three invariants contribute
\cite{Conroy:2015nva}
\begin{align}
R\,\FR{1}R&\to 0,\nonumber\\
R_{\mu\nu}\FR{2}R^{\mu\nu}&\to
\tfrac14\,h^{\mu\nu}\Box^2\,\FR{2}(\Box)\,h_{\mu\nu},\nonumber\\
R_{\mu\nu\rho\sigma}\FR{3}R^{\mu\nu\rho\sigma}&\to
h^{\mu\nu}\Box^2\,\FR{3}(\Box)\,h_{\mu\nu},
\label{eq:TTquad}
\end{align}
with no explicit $D$ dependence (no $\eta_{\mu\nu}\eta^{\mu\nu}$ traces
survive on TT modes). Adding the Einstein--Hilbert piece
$\tfrac14h^{\mu\nu}\Box h_{\mu\nu}$ and varying, the exact field equation
along $\lambda_\mu\lambda_\nu$ is
$a(\Box)\Box H = -16\pi\GN\,T_{uu}$, with $a(\Box)$ given by
\eqref{eq:aRiemann}. The basis map \eqref{eq:basismap}, which follows from
inserting the decomposition \eqref{eq:weyldecomp} into
$C\,F_3(\Box)\,C$, then yields \eqref{eq:aD}:
\begin{equation}
\FR{2}+4\FR{3}=F_2-\frac{4F_3}{D-2}+4F_3
=F_2+\frac{4(D-3)}{D-2}F_3 .
\label{eq:cDderive}
\end{equation}
The same substitution in the constraint \eqref{eq:constraintR} gives
\eqref{eq:constraintD}:
$2F_1+F_2+\big[2-\tfrac{4}{D-2}+\tfrac{4}{(D-1)(D-2)}\big]F_3
=2F_1+F_2+\tfrac{2(D-3)}{D-1}F_3$.

\emph{Route B (covariant reduction on the type-N background).} On \eqref{eq:ppwave} all curvature invariants vanish and every rank-2 tensor
built from curvature is of the form \eqref{eq:TNS}
\cite{Lousto:1996ep,Kuchynka:2018sbe}, so the variation of each invariant
can be evaluated term by term. The $F_2$ tower reduces using
$\Box^n R_{\mu\nu}=-\tfrac12\lambda_\mu\lambda_\nu\,\partial_\perp^{2n}
\partial_\perp^2 H$ and the vanishing of all terms quadratic in the
curvature on type N \cite{Kilicarslan:2019njc,Kuchynka:2018sbe}.
For the $F_3$ tower we use the contracted Bianchi
identity: from \eqref{eq:weyldecomp} with $R=0$,
\begin{equation}
\nabla^\beta C_{\beta\mu\alpha\nu}
=\frac{2(D-3)}{D-2}\,\nabla_{[\alpha}S_{\nu]\mu},
\label{eq:bianchiD}
\end{equation}
so that on the $pp$-wave (where the commutators of covariant derivatives
acting on $S_{\mu\nu}$ vanish)
\begin{equation}
\nabla^\alpha\nabla^\beta C_{\beta\mu\alpha\nu}
=\frac{D-3}{D-2}\,\Box S_{\mu\nu},
\label{eq:bianchi2D}
\end{equation}
generalizing the $D=4$ identity
$\nabla^\alpha\nabla^\beta C_{\beta\mu\alpha\nu}=\tfrac12\Box R_{\mu\nu}$
used in \cite{Kilicarslan:2019njc}. In the normalization of
Sec.~\ref{sec:intro} the Weyl term of \eqref{eq:actionD} contributes to
$E_{\mu\nu}$ the second-derivative term
$4\Ms^{-2}\nabla^\alpha\nabla^\beta(F_3C_{\beta\mu\alpha\nu})$, plus terms of
second order in the curvature that vanish on type N; by \eqref{eq:bianchi2D}
this is $c_D\,\Ms^{-2}\,\Box F_3S_{\mu\nu}$ with $c_D=4(D-3)/(D-2)$, as in
\eqref{eq:aD}. We also verified \eqref{eq:aRiemann} and $c_D$, for constant
form factors, by varying the action symbolically on \eqref{eq:ppwave} with
arbitrary $H(u,x_\perp)$ in $D=4$, 5 and 6. As an external check, the explicit
reduced equations of quadratic gravity in arbitrary dimension obtained in
\cite{Kuchynka:2018sbe} [their Eqs.~(37)--(39)] give, on a flat background,
$a_1/a_0=\beta$ in our normalization of the couplings and no Gauss--Bonnet
contribution, in agreement with the constant-form-factor limit of
\eqref{eq:aD}.

\section{Green functions}
\label{app:green}

We denote by ${\cal G}_d(\rho)$ the radial Green function of
$a(\nabla^2)\nabla^2$ in $d$ Euclidean dimensions,
$-a(\nabla^2)\nabla^2{\cal G}_d=\delta^{(d)}$, with $d=D-2$ for the shock
wave ($\rho=|x_\perp|$) and $d=D-1$ for static sources ($\rho\to r$); $D$
always denotes the spacetime dimension. For $a=1$ it is
$G^{(0)}_d(\rho)=\Gamma(\tfrac d2-1)/[4\pi^{d/2}\rho^{d-2}]$ for $d>2$ and
$-\ln(\rho/\rho_0)/2\pi$ for $d=2$; the Green function of $m_j^2-\nabla^2$
is
\begin{equation}
G^{(m_j)}_d(\rho)=\frac{1}{(2\pi)^{d/2}}
\left(\frac{m_j}{\rho}\right)^{\!\frac d2-1} K_{\frac d2-1}(m_j\rho),
\label{eq:yukawa}
\end{equation}
so that for the local theories, by \eqref{eq:partialfractions},
\begin{equation}
{\cal G}_d(\rho)=G^{(0)}_d(\rho)+\sum_{j=1}^{N}w_j\,G^{(m_j)}_d(\rho).
\label{eq:GFlocal}
\end{equation}
For the exponential form factor, the heat-kernel representation
$e^{-k^2/\Ms^2}/k^2=\int_{1/\Ms^2}^{\infty}\dd\tau\,e^{-\tau k^2}$ gives
[Eq.~(4.11) of \cite{Frolov:2015usa}]
\begin{equation}
{\cal G}_d(\rho)=\frac{\gamma\!\left(\frac d2-1,
\frac{\Ms^2\rho^2}{4}\right)}{4\pi^{d/2}\rho^{d-2}},
\label{eq:GFgreen}
\end{equation}
whence \eqref{eq:fDGF}, $f_D=16\pi\GN p\,{\cal G}_{D-2}$, and
\eqref{eq:PhiD}, $\Phi_D=-8\pi\GN m\,\tfrac{D-3}{D-2}\,{\cal G}_{D-1}$.
Expanding
$\gamma(\kappa,x)=x^\kappa\sum_{l\geq0}(-x)^l/[l!(\kappa+l)]$ yields
\eqref{eq:fD0} and \eqref{eq:fppD}; the $D\to4$ limit follows from
$\gamma(\kappa,x)=1/\kappa-\gamma_E+\Ei(-x)+{\cal O}(\kappa)$ with the
$1/\kappa$ pole absorbed in $\rho_0$. All closed forms in the text were
verified numerically against the Hankel transforms \eqref{eq:hankel} to at
least six significant figures for $D=4,5,6,7,9$.

\section{Graviton probes of the shock wave}
\label{app:probe}

We derive the coupling of on-shell gravitons to the wave for the action
\eqref{eq:actionD} with $F_3=0$. Write
$g_{\mu\nu}=\eta_{\mu\nu}+H_{\mu\nu}+h_{\mu\nu}$, with
$H_{\mu\nu}=H\lambda_\mu\lambda_\nu$ the wave and $h_{\mu\nu}$ the probe, and
let $h$ and $h'$ be on-shell gravitons of flat space,
$R^{(1)}_{\mu\nu}[h]=R^{(1)}_{\mu\nu}[h']=0$, where a superscript $(k)$
denotes the part of order $k$ in the fields. Their coupling to the wave is
the part $S_3$ of the action that is trilinear in $(h,h',H)$. Each term of
$R_{\mu\nu}F_2(\Box)R^{\mu\nu}$ contains two Ricci tensors. In a trilinear
term either both are of first order, and one of them is then
$R^{(1)}_{\mu\nu}[h]$ or $R^{(1)}_{\mu\nu}[h']$ and vanishes (this covers
the variations of $\sqrt{-g}$, of the inverse metrics and of the
d'Alembertians in $F_2$), or one of them is of second order, and the only
surviving term is
$2R^{(1)}_{\mu\nu}[H]\,F_2(\Box)\,R^{(2)\mu\nu}[h,h']$, with the flat
$\Box$. The term $RF_1(\Box)R$ does not contribute, since also
$R^{(1)}[H]=0$. The Einstein--Hilbert term gives
$-G^{(2)\mu\nu}[h,h']H_{\mu\nu}$, and
$G^{(2)\mu\nu}\lambda_\mu\lambda_\nu=R^{(2)\mu\nu}\lambda_\mu\lambda_\nu$
on shell. Using
$R^{(1)}_{\mu\nu}[H]=-\tfrac12\lambda_\mu\lambda_\nu\Box H$ and integrating
by parts,
\begin{equation}
S_3=-\frac{1}{16\pi\GN}\int\!\dd^Dx\,
R^{(2)\mu\nu}[h,h']\,\lambda_\mu\lambda_\nu\;a(\Box)H ,
\label{eq:vertex}
\end{equation}
with $a(\Box)=1+\Box F_2(\Box)/\Ms^2$: this is the coupling of GR with $H$
replaced by $a(\Box)H$, for all polarizations. For the wave of a null
particle $a(\partial_\perp^2)H=H_{\rm GR}$ by \eqref{eq:masterD}, so that
on-shell gravitons couple to the AS wave of GR, and their eikonal phase and
delay $\Delta v$ are those of GR. A minimally coupled matter probe, in
contrast, couples through $\tfrac12H_{\mu\nu}T^{\mu\nu}$ to $H$ itself.

We verified \eqref{eq:vertex} by computing symbolically the three-point
function of ${\cal L}=\sqrt{-g}\,(R+\alpha R^2+\beta R_{\mu\nu}R^{\mu\nu}
+\beta_2R_{\mu\nu}\Box R^{\mu\nu})$ in $D=5$, for two on-shell gravitons of
arbitrary polarizations and a wave of arbitrary transverse momentum $q$:
its ratio to the GR vertex is $1-\beta q^2+\beta_2q^4=a(-q^2)$, and $\alpha$
drops out.

The same conclusion follows from the probe equation. Linearizing the field
equations of quadratic gravity ($F_2=\beta\Ms^2$) around the wave we find,
for a transverse-traceless $h_{ij}$,
\begin{equation}
(1+\beta\bar\Box)\,\bar\Box h_{ij}
=4\beta\,(\partial_\perp^2H)\,\partial_v^2h_{ij},
\label{eq:probeQG}
\end{equation}
with
$\bar\Box=-4(\partial_u\partial_v+H\partial_v^2)+\partial_\perp^2$ the
d'Alembertian of \eqref{eq:ppwave} acting on each component, together with
constraint equations for the components $h_{u\mu}$; these are of first order
in $H$ and, in the harmonic gauge, do not enter the transverse-traceless
part of the $ij$ equations at that order. The right-hand side,
$-8\beta R_{uu}\,\partial_v^2h_{ij}$, is absent from Eq.~(3.8) of
\cite{Edelstein:2021jyu}; it vanishes for the vacuum wave of GR but not for
\eqref{eq:fDlocal}. [For $h_{ij}$ independent of $x_\perp$,
\eqref{eq:probeQG} reads
$(1+\beta\bar\Box_0)\bar\Box_0h_{ij}
=8\beta(\partial_\perp^2H)\partial_v^2h_{ij}$ with
$\bar\Box_0=-4(\partial_u\partial_v+H\partial_v^2)$ the operator used in
\cite{Edelstein:2021jyu}.] To first order in $H$, with
$h_{ij}=h^{(0)}_{ij}+h^{(1)}_{ij}$ and $\Box h^{(0)}_{ij}=0$,
\begin{align}
h^{(1)}_{ij}&=\Box^{-1}\big\{4\big[(1+\beta\partial_\perp^2)H\big]
\partial_v^2h^{(0)}_{ij}\big\}\nonumber\\
&\quad-\beta\,(1+\beta\Box)^{-1}\big\{4\beta\,(\partial_\perp^2H)\,
\partial_v^2h^{(0)}_{ij}\big\}.
\label{eq:probe1}
\end{align}
The first term is the response of a graviton of GR to the wave
$(1+\beta\partial_\perp^2)H=H_{\rm GR}$, and the second propagates with the
massive spin-two propagator. Equivalently, the massless graviton propagates
on the metric $\tilde g_{\mu\nu}=g_{\mu\nu}-2\beta R_{\mu\nu}$ (for $R=0$),
which maps the fourth-order wave into the AS wave [Eq.~(3.14) of
\cite{Edelstein:2021jyu}]. For a general form factor the corresponding
metric is $\tilde g_{\mu\nu}=g_{\mu\nu}-2\Ms^{-2}F_2(\Box)R_{\mu\nu}$, which
maps the exact shock wave of any theory with $F_3=0$ into the AS wave, since
$R_{\mu\nu}=-\tfrac12\lambda_\mu\lambda_\nu\partial_\perp^2H$ exactly; in the
ghost-free theory $1/a$ is entire and the remainder analogous to the second
term of \eqref{eq:probe1} has no poles. For the six-derivative term
$R_{\mu\nu}\Box R^{\mu\nu}$ the transverse equations contain, in addition,
polarization-dependent terms of the form
$\partial_i\partial_k(\partial_\perp^2H)\,\partial_v^2h_{kj}$; the
three-point function shows that the on-shell coupling \eqref{eq:vertex} is
nevertheless polarization independent. For $F_3\neq0$ the term
$C_{\mu\nu\rho\sigma}F_3(\Box)C^{\mu\nu\rho\sigma}$ contributes through
$R^{(1)}_{\mu\nu\rho\sigma}[h]\neq0$ and the three-graviton vertex is in
general modified \cite{Camanho:2014apa,Dona:2015tra}.

\end{document}